%% file: AnisotropicGhosts.tex
\documentclass[a4paper,11pt]{article}
\pdfoutput=1

\usepackage{flafter}
\usepackage{jheppub}
\usepackage[T1]{fontenc}
\usepackage{tensor}
\usepackage{booktabs}
\usepackage{array}
\usepackage{amsthm}
\usepackage{tikz}
\usetikzlibrary{arrows.meta}
\usepackage{bm}
\usepackage[nameinlink]{cleveref}
\Crefname{appsec}{Appendix}{Appendices}
\crefname{appsec}{Appendix}{Appendices}
\crefname{appendix}{Appendix}{Appendices}

\graphicspath{{./figures/}{./}}

\renewcommand{\figurename}{{\textbf{Figure}}}
\renewcommand{\thefigure}{{\textbf{\arabic{figure}}}}
\renewcommand{\tablename}{{\textbf{Table}}}
\renewcommand{\thetable}{{\textbf{\arabic{table}}}}

\newtheorem{lemma}{Lemma}
\newtheorem{proposition}{Proposition}

\newcommand{\cN}{\mathcal{N}}
\newcommand{\cL}{\mathcal{L}}
\newcommand{\cH}{\mathcal{H}}
\newcommand{\cG}{\mathcal{G}}
\newcommand{\cA}{\mathcal{A}}
\newcommand{\cB}{\mathcal{B}}
\newcommand{\cK}{\mathcal{K}}
\newcommand{\cT}{\mathcal{T}}
\newcommand{\cC}{\mathcal{C}}
\newcommand{\cZ}{\mathcal{Z}}
\newcommand{\cP}{\mathcal{P}}
\newcommand{\cD}{\mathcal{D}}
\newcommand{\cW}{\mathcal{W}}
\newcommand{\cV}{\mathcal{V}}
\newcommand{\cE}{\mathcal{E}}
\newcommand{\cQ}{\mathcal{Q}}
\newcommand{\Mp}{M_{\rm P}}

\title{Anisotropic ghosts in cosmological and quasitopological gravities}

\author[a]{Carlos Pastor-Marcos}
\affiliation[a]{Institut f\"ur Theoretische Physik, Ruprecht-Karls-Universit\"at Heidelberg,\\ Philosophenweg 16, 69120 Heidelberg, Germany}
\emailAdd{pastor\_c@thphys.uni-heidelberg.de}

\abstract{\emergencystretch=1em
Higher-curvature gravities generally propagate more degrees of freedom than general relativity. Cosmological and quasitopological gravities, however, are designed to keep second-order equations on Friedmann-Lema\^itre-Robertson-Walker (FLRW) and static spherically symmetric backgrounds, respectively, and thus open purely geometric routes to inflation and regular black holes. In this work, we ask whether this property survives in a slightly anisotropic Universe. We describe the curvature of Bianchi I spacetimes by six eigenvalues, pictured as the edges of a graph with four vertices, so that every polynomial invariant of the Riemann tensor becomes a polynomial in them, symmetric under any relabeling of the vertices. We first show that, on generic Bianchi I backgrounds, the polynomial densities with second-order equations reduce to the Lovelock ones, so that every polynomial cosmological gravity that does not do so has fourth-order equations there. A single number on FLRW backgrounds then splits them into two branches. In the first, the extra modes appear on FLRW wherever this number is non-zero. In the second, they are invisible on FLRW, and a trace lemma based on permutation symmetry alone shows that near it their kinetic matrix is traceless, with no definite sign unless it vanishes at first order. For its cubic family, we obtain in closed form the rates of the homogeneous modes around de Sitter, which also depend on a coupling absent from the Friedmann equation. For any direction of the shear, one of them grows at a rate proportional to the inverse square root of the anisotropy, and we recover the known instability of cubic geometric inflation. Finally, we find that two non-polynomial quasitopological densities have fourth-order equations on generic Bianchi I and are not smooth at FLRW, these results showing that second-order Friedmann equations hide extra modes rather than remove them.
}

\begin{document}
\maketitle
\flushbottom

\section{Introduction}
\label{sec:intro}

General Relativity (GR) occupies a special place among the metric theories of gravity. In four dimensions, the only Lagrangian densities built from the metric and the curvature whose field equations are of second order on every background are a cosmological constant and the Ricci scalar, together with the Gauss-Bonnet term, which is a total derivative there \cite{Lovelock:1971yv}. Any other density has equations of higher order on generic backgrounds, and it therefore generically propagates additional degrees of freedom (d.o.f.). In this context, Ostrogradsky's theorem states that a Lagrangian that depends non-degenerately on second time derivatives has a Hamiltonian unbounded from below, so that these d.o.f.\ then include a ghost \cite{Woodard:2015zca}.

A way of avoiding these extra d.o.f.\ that has received much attention consists in asking for second-order equations only on the backgrounds with a given symmetry, instead of on every background. The \textbf{quasitopological gravities} and their generalizations follow this route for static and spherically symmetric configurations \cite{Oliva:2010eb,Myers:2010ru,Bueno:2016xff,Hennigar:2017ego}. Applied to Friedmann-Lema\^itre-Robertson-Walker (FLRW) spacetimes, the same idea gives the so-called \textbf{cosmological gravities}, whose Friedmann equations stay of second order at any order in the curvature. Summing the whole tower of such terms then replaces the Friedmann equation by one that involves a function of $H^2$ (with $H$ the Hubble rate), and an inflationary phase can thus be driven by the geometry alone, i.e., without an inflaton. This scenario is known as \textbf{geometric inflation} \cite{Arciniega:2018fxj,Arciniega:2018tnn,Edelstein:2020nhg}, and its cubic density is the five-dimensional quasitopological one written in four dimensions \cite{Cisterna:2018tgx}. These theories were classified in \cite{Moreno:2023arp}, where it was also shown that their scalar perturbations obey equations with no more than two time derivatives; and more recently, four-dimensional non-polynomial quasitopological gravities have been constructed \cite{Bueno:2025zaj,Borissova:2026wmn}. They have regular black holes as vacuum solutions, and their modified Friedmann equations have been proven to admit non-singular cosmologies \cite{Borissova:2026klg}.

The good behavior of all these theories is, however, tied to the symmetry of the background. What happens, then, when this symmetry is relaxed? For cosmology, the simplest way of doing so is to give up isotropy while keeping homogeneity. This question has been addressed so far for individual theories. For functions of the Ricci scalar and the Gauss-Bonnet term, a d.o.f. that is absent on FLRW reappears as a ghost on Kasner-type backgrounds \cite{DeFelice:2010hg}. For the cubic theory of geometric inflation, the perturbations of a Bianchi I background with two equal scale factors were studied in \cite{Pookkillath:2020iqq}, and their analysis revealed a ghost and a tachyonic instability in the isotropic limit, with a time scale much shorter than the Hubble time. The same theory was analyzed on a general Bianchi I background in \cite{BeltranJimenez:2020lee}, and their study shows, in a complementary way, that the terms with the highest derivatives of the shear vanish linearly with the anisotropy, so that the FLRW solutions lie on a singular surface in phase space and are strongly coupled. The same authors found that the quartic, quintic and sextic densities of geometric inflation keep their higher-derivative terms on FLRW backgrounds with $\dot H\neq0$, which leaves open whether other combinations of the same order behave better. Concerning the perturbations, the tensor modes of a cosmological gravity are not of second order in general, and the conditions under which they are were left as an open question in \cite{Moreno:2023arp}. Densities for which they are of second order in time have been constructed up to quartic order \cite{Cano:2020oaa}.

This paper grew out of the instabilities found in \cite{DeFelice:2010hg,Pookkillath:2020iqq}, and its aim is to understand where they come from. To this end, we ask whether the behavior displayed by these individual theories is a property of the whole class, and whether the non-polynomial quasitopological cosmologies escape it. To treat a whole family of theories at once, we work within the homogeneous sector, i.e., with Bianchi I backgrounds and their homogeneous perturbations. On these backgrounds, the Riemann tensor can be regarded as a linear operator acting on the six planes spanned by pairs of directions, as in the Petrov classification \cite{Stephani:2003tm}, and in the frame adapted to the three axes this operator is diagonal. The curvature is then described by six eigenvalues, one for each plane, and we shall show that every polynomial invariant of the Riemann tensor is a polynomial in them that is symmetric under the permutations of the four frame labels, time included. Thus, the order of the equations of a given density is decided by elementary properties of a symmetric polynomial. Neither ingredient is actually new on its own. The eigenvalues of the curvature operator were already used in \cite{Deser:2005pc} to construct the curvature invariants of static and spherically symmetric geometries, and the polynomials in variables attached to the edges of a graph that do not change when its vertices are relabeled have been studied in invariant theory \cite{Aslaksen:1996,Thiery:2000}. These tools, however, do not seem to have been combined so far to study higher-curvature gravities on anisotropic backgrounds, and it is precisely combining them that will allow us to leave the theory-by-theory approach and treat whole classes of densities at once.

In this sense, some of our results follow from the permutation symmetry alone, before any density is chosen. We first ask which polynomial densities keep second-order equations on a generic Bianchi I background, and the answer can be regarded as the counterpart of Lovelock's theorem \cite{Lovelock:1971yv} within the homogeneous sector. We then turn to FLRW and its neighborhood, where the extra modes of a cosmological gravity may already be visible on the isotropic background or appear only once a small anisotropy is switched on. In the second case, we shall see that this symmetry says a good deal about their kinetic terms, and leaves little room for these modes to be healthy. Next, we study the cubic densities of this kind, a family that contains the theory of \cite{Pookkillath:2020iqq,BeltranJimenez:2020lee}, and compute the rates of their homogeneous modes around de Sitter, whose physical meaning requires some care. Lastly, we evaluate two non-polynomial quasitopological densities, one from each of \cite{Bueno:2025zaj,Borissova:2026wmn}, on generic Bianchi I backgrounds.

This paper is organized as follows. \Cref{sec:setup} introduces the eigenvalue description of the Bianchi I curvature and the criterion that decides the order of the equations. \Cref{sec:nearIso} deals with the cosmological gravities near isotropy, \Cref{sec:instability} with the homogeneous modes of the cubic family, and \Cref{sec:nonpoly} with the two non-polynomial densities. Of the two general statements of \Cref{sec:setup,sec:nearIso}, \Cref{prop:lovelock} holds for any polynomial density, and the trace lemma for any second-branch density whose Hessian is differentiable at FLRW. We conclude in \Cref{sec:conclusions}. \Cref{app:cubic} collects the cubic invariants, and \Cref{app:rates} derives the rates of \Cref{sec:instability}.

\section{Bianchi I through the curvature eigenvalues}
\label{sec:setup}

\subsection{Eigenvalues, edges and the permutation symmetry}
\label{sec:eigen}

The first step is to find variables in which the curvature of an anisotropic universe is simple enough to treat all the densities at once. The simplest anisotropic universe is described by the Bianchi I metric \cite{Ellis:1968vb}, which keeps the homogeneity of FLRW but lets each of its three axes expand at its own rate. Its line element reads
\begin{equation}
	ds^2 = -\cN(t)^2dt^2+\sum_{i=1}^{3}a_i(t)^2\,dx_i^2 ,
	\label{eq:BI}
\end{equation}
where $\cN$ is the lapse function and $a_i$ are the three scale factors, and we will denote their derivatives with respect to the time $t$ by a dot throughout this work. When the $a_i$ coincide, \labelcref{eq:BI} naturally reduces to the spatially flat FLRW metric. Note that by Bianchi I we always mean this diagonal form, and that the off-diagonal components of a general homogeneous metric with flat spatial sections enter only as perturbations of it, as in \Cref{sec:comparison,app:rates}.

What will allow us to prove most of the results of this paper in a few lines is a property of the curvature of \labelcref{eq:BI} that is simple to state, but powerful once it is put to work. To get there, let us first recall a way of looking at the Riemann tensor that is standard in the classification of spacetimes \cite{Stephani:2003tm}, but has been used much less in the study of higher-curvature gravities. The tensor $R\indices{^{\mu\nu}_{\rho\sigma}}$ is antisymmetric in $\mu\nu$ and in $\rho\sigma$. Each of these pairs therefore does not really label two directions, but the plane that they span, i.e., an infinitesimal piece of surface, which is called a \textbf{bivector}. In four dimensions there are six such planes, and the Riemann tensor can thus be seen as a $6\times6$ matrix that acts on them.\footnote{Consider, for instance, the familiar case of a two-dimensional surface, whose curvature at each point is a single number, the Gaussian curvature. In four dimensions, the diagonal entry of this matrix for a given plane is the so-called sectional curvature of that plane, which generalizes the Gaussian curvature of a surface, while its off-diagonal entries mix different planes. Some readers may find useful the pedagogical discussion of these ideas in Box 14.1 of \cite{Misner:1973prb}.}

For the Bianchi I metric, this matrix is diagonal in the orthonormal frame adapted to the three axes, $e_0=\cN^{-1}\partial_t$ and $e_i=a_i^{-1}\partial_i$, i.e., in the basis of unit vectors along the time direction and the three axes. We shall label these four directions by $a,b,\ldots\in\{0,1,2,3\}$, keeping $i,j,\ldots\in\{1,2,3\}$ for the spatial ones. That the matrix is diagonal follows from a symmetry of \labelcref{eq:BI}. Each reflection of one axis, $x_i\to-x_i$, is an isometry of \labelcref{eq:BI}, and it flips the sign of every frame component of the curvature in which the label $i$ appears an odd number of times. Since the components depend only on time, those must vanish. A component that mixes two different planes contains at least two labels only once, and at least one of them is spatial, and only the diagonal entries survive. Their values follow from the standard computation of the Riemann tensor, for which the only non-vanishing Christoffel symbols are
\begin{equation}
	\Gamma\indices{^t_{tt}} = \frac{\dot\cN}{\cN}, \qquad \Gamma\indices{^t_{ii}} = \frac{a_i\dot a_i}{\cN^2}, \qquad \Gamma\indices{^i_{ti}} = \frac{\dot a_i}{a_i} .
	\label{eq:christoffel}
\end{equation}
From them, one finds the six eigenvalues
\begin{equation}
	\lambda_{ab} \equiv R\indices{^{ab}_{ab}} \ \ \text{(no sum)}: \qquad \lambda_{0i} = \frac{1}{\cN a_i}\frac{d}{dt}\left(\frac{\dot a_i}{\cN}\right), \qquad \lambda_{ij} = \frac{\dot a_i\dot a_j}{\cN^2a_ia_j} \quad (i\neq j),
	\label{eq:eigen}
\end{equation}
where the frame components $R\indices{^{ab}_{ab}}$, i.e., the components in the basis $e_a$, coincide with the coordinate ones. This is because each $e_a$ is a coordinate vector times a factor, and these factors cancel since every label of $R\indices{^{ab}_{ab}}$ appears once up and once down. In practice, one therefore computes the Riemann tensor in the coordinates of \labelcref{eq:BI} and reads off the eigenvalues without any change of basis. Alternatively, the same eigenvalues can be obtained directly in the orthonormal frame with the method of curvature 2-forms, see Secs.\ 14.5 and 14.6 of \cite{Misner:1973prb}. The three eigenvalues $\lambda_{0i}$ contain the accelerations, and for $\cN=1$ they reduce to $\ddot a_i/a_i$, which is the relative acceleration of nearby comoving observers along the axis $i$. The other three, $\lambda_{ij}$, contain only the Hubble rates of the three axes, in the simple form
\begin{equation}
	\lambda_{ij} = H_iH_j, \qquad H_i \equiv \frac{\dot a_i}{\cN a_i} .
	\label{eq:hubble}
\end{equation}
The reason is that the spatial sections of \labelcref{eq:BI} are flat, and their curvature in spacetime comes only from the way in which they are embedded, i.e., from their extrinsic curvature.\footnote{The situation is analogous to that of static and spherically symmetric geometries, whose curvature operator is also diagonal \cite{Deser:2005pc}. There, the two angular directions are equivalent, and the six eigenvalues reduce to four functions, namely the curvatures of the planes $(t,r)$, $(t,\theta)$, $(r,\theta)$ and $(\theta,\phi)$.}

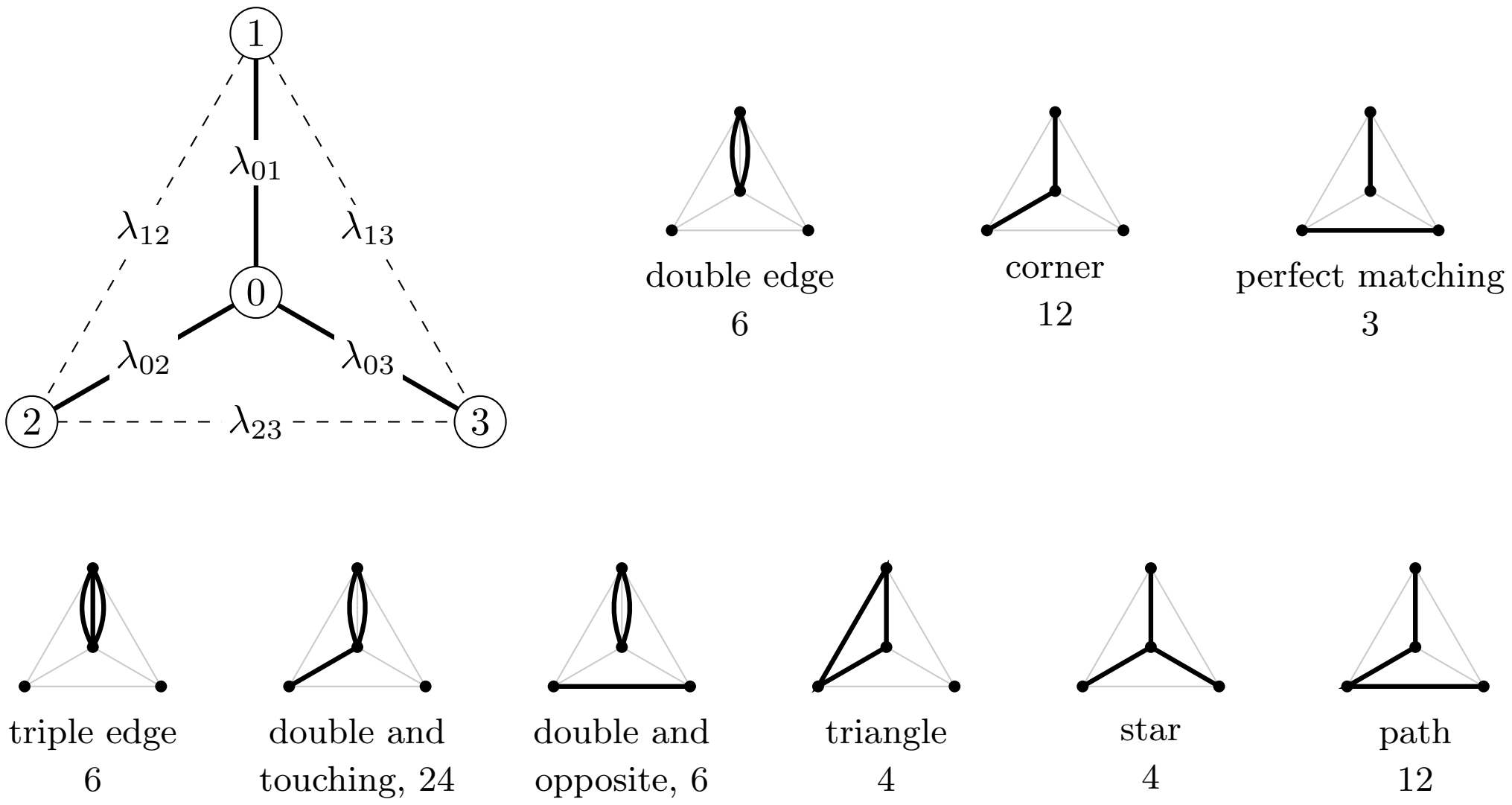
\begin{figure}[t]
	\centering
	\begin{tikzpicture}[font=\small,
		vtx/.style={circle,draw,fill=white,inner sep=0pt,minimum size=13pt},
		lbl/.style={fill=white,inner sep=1.5pt},
		sv/.style={circle,fill=black,inner sep=0pt,minimum size=3pt},
		bg/.style={gray!40,thin},
		hl/.style={very thick}]
		\coordinate (v0) at (0,0);
		\coordinate (v1) at (90:2.3);
		\coordinate (v2) at (210:2.3);
		\coordinate (v3) at (330:2.3);
		\draw[dashed] (v1) -- node[lbl] {$\lambda_{12}$} (v2);
		\draw[dashed] (v2) -- node[lbl] {$\lambda_{23}$} (v3);
		\draw[dashed] (v1) -- node[lbl] {$\lambda_{13}$} (v3);
		\draw[very thick] (v0) -- node[lbl,pos=0.5] {$\lambda_{01}$} (v1);
		\draw[very thick] (v0) -- node[lbl,pos=0.5] {$\lambda_{02}$} (v2);
		\draw[very thick] (v0) -- node[lbl,pos=0.5] {$\lambda_{03}$} (v3);
		\node[vtx] at (v0) {$0$};
		\node[vtx] at (v1) {$1$};
		\node[vtx] at (v2) {$2$};
		\node[vtx] at (v3) {$3$};
		\newcommand{\minigraph}[3]{%
			\begin{scope}[shift={#1}]
				\coordinate (w0) at (0,0); \coordinate (w1) at (90:0.7);
				\coordinate (w2) at (210:0.7); \coordinate (w3) at (330:0.7);
				\foreach \p/\q in {w0/w1,w0/w2,w0/w3,w1/w2,w1/w3,w2/w3} \draw[bg] (\p) -- (\q);
				#2
				\foreach \p in {w0,w1,w2,w3} \node[sv] at (\p) {};
				\node[font=\footnotesize,align=center,anchor=north] at (0,-0.5) {#3};
			\end{scope}}
		\minigraph{(4.3,0.9)}{\draw[hl] (w0) to[bend left=20] (w1); \draw[hl] (w0) to[bend right=20] (w1);}{double edge\\$6$}
		\minigraph{(7.1,0.9)}{\draw[hl] (w1) -- (w0) -- (w2);}{corner\\$12$}
		\minigraph{(9.9,0.9)}{\draw[hl] (w0) -- (w1); \draw[hl] (w2) -- (w3);}{perfect matching\\$3$}
		\minigraph{(-1.45,-3.15)}{\draw[hl] (w0) to[bend left=28] (w1); \draw[hl] (w0) -- (w1); \draw[hl] (w0) to[bend right=28] (w1);}{triple edge\\$6$}
		\minigraph{(0.9,-3.15)}{\draw[hl] (w0) to[bend left=20] (w1); \draw[hl] (w0) to[bend right=20] (w1); \draw[hl] (w0) -- (w2);}{double and\\touching, $24$}
		\minigraph{(3.25,-3.15)}{\draw[hl] (w0) to[bend left=20] (w1); \draw[hl] (w0) to[bend right=20] (w1); \draw[hl] (w2) -- (w3);}{double and\\opposite, $6$}
		\minigraph{(5.6,-3.15)}{\draw[hl] (w0) -- (w1) -- (w2) -- (w0);}{triangle\\$4$}
		\minigraph{(7.95,-3.15)}{\draw[hl] (w0) -- (w1); \draw[hl] (w0) -- (w2); \draw[hl] (w0) -- (w3);}{star\\$4$}
		\minigraph{(10.3,-3.15)}{\draw[hl] (w1) -- (w0) -- (w2) -- (w3);}{path\\$12$}
	\end{tikzpicture}
	\caption{Top left: the six eigenvalues of the Riemann tensor of the Bianchi I metric, drawn as the edges of the complete graph on the four frame labels. The time edges (solid) meet at the vertex $0$ and contain the accelerations of the scale factors, while the space edges (dashed) contain only the Hubble rates. Top right: the three products of two eigenvalues, drawn as thick edges of the same graph, with the number of ways in which each of them can be placed on the four vertices. Bottom: the same for the six products of three eigenvalues.}
	\label{fig:graph}
\end{figure}

Each eigenvalue is thus labeled by the two frame directions that span its plane, and each pair of different directions appears exactly once. For pedagogical reasons, it will turn out to be particularly useful to picture this structure as a graph. To do so, we draw the four frame directions $0,1,2,3$ as points, called vertices, and join every pair of them by a line, called an edge, which carries the eigenvalue $\lambda_{ab}$ of the corresponding plane. The result is the complete graph on four vertices, shown in the left panel of \Cref{fig:graph} (the reader may picture it as a tetrahedron seen from above, with the vertex $0$ at its apex). The three edges that meet at the vertex $0$, which we call \textbf{time edges}, are the eigenvalues $\lambda_{0i}$ and carry the accelerations, while the other three, the \textbf{space edges} $\lambda_{ij}$, depend \mbox{only on the Hubble rates.}

Any polynomial invariant of the Riemann tensor can now be written in terms of the six edges. The Ricci scalar is the sum of the components $R\indices{^{ab}_{ab}}$ over all the ordered pairs, in which each plane appears twice, as $ab$ and as $ba$. The Ricci tensor is diagonal in the same frame, $R\indices{^a_b}=\sum_cR\indices{^{ac}_{bc}}$, and its entry for the direction $a$ is the sum of the three edges that meet at the vertex $a$. In the square of the Riemann tensor, each plane contributes four equal terms, $(ab,ab)$, $(ab,ba)$, $(ba,ab)$ and $(ba,ba)$. Altogether,
\begin{subequations}
	\label{eq:invariants}
	\begin{align}
		R &= 2\sum_{a<b}\lambda_{ab}, \label{eq:invR}\\
		R_{\mu\nu}R^{\mu\nu} &= \sum_{a=0}^{3}\bigg(\sum_{b\neq a}\lambda_{ab}\bigg)^2, \label{eq:invRic}\\
		R_{\mu\nu\rho\sigma}R^{\mu\nu\rho\sigma} &= 4\sum_{a<b}\lambda_{ab}^2, \label{eq:invRiem}
	\end{align}
\end{subequations}
where all the labels run from $0$ to $3$ and $\sum_{a<b}$ is a sum over the six edges. These expressions have a direct reading on the graph of \Cref{fig:graph}, and it is the one we shall use for every invariant from now on. The Ricci scalar is simply twice the sum of the edges, the Ricci square is a sum over the vertices of the squared sums of the edges that meet at each of them, and the square of the Riemann tensor is four times the sum of the squared edges.

Let us now see why this picture is useful. A product of eigenvalues such as $\lambda_{01}\lambda_{23}$ or $\lambda_{01}^2$ can be drawn by thickening the corresponding edges on the same graph, an edge being drawn twice if its eigenvalue appears squared. In this way, each monomial becomes a small graph drawn on the four vertices, and any of these invariants, being a polynomial in the eigenvalues, is a sum of such graphs. The advantage of the drawing is that it shows at a glance which eigenvalues share a direction, since two eigenvalues do so precisely when their edges meet at a vertex.

This might sound a bit abstract, but it turns out to be surprisingly convenient. Let us take an explicit look at the products of two eigenvalues, i.e., at the invariants that are quadratic in the curvature, which we shall need in \Cref{sec:secondorder}. Two edges can be placed on the graph in only three ways, shown in the top row of \Cref{fig:graph}. They can be the same edge taken twice, i.e., a \textbf{double edge}, two edges that meet at a vertex, which we shall call a \textbf{corner}, or two edges that do not touch. In the last case, the two edges pair up the four vertices, and such a pair is known in graph theory as a \textbf{perfect matching}. We collect the products of each kind in the three sums
\begin{equation}
	S_{\rm d} \equiv \sum_{a<b}\lambda_{ab}^2, \qquad S_{\rm c} \equiv \sum_{a=0}^{3}\ \sum_{\substack{b<c\\ b,c\neq a}}\lambda_{ab}\lambda_{ac}, \qquad S_{\rm m} \equiv \lambda_{01}\lambda_{23}+\lambda_{02}\lambda_{13}+\lambda_{03}\lambda_{12},
	\label{eq:graphsums}
\end{equation}
which contain $6$, $12$ and $3$ terms, respectively. We can now expand the squares in \labelcref{eq:invariants}, and every product of two different edges is either a corner or a perfect matching. For instance, in \labelcref{eq:invRic}, each edge enters the sums of its two endpoints, which gives $2S_{\rm d}$, while each corner appears once, at the vertex where its two edges meet, with a factor of two from the square. In this way, the invariants \labelcref{eq:invariants}, sorted by graph, read
\begin{subequations}
	\label{eq:quadgraphs}
	\begin{align}
		R^2 &= 4S_{\rm d}+8S_{\rm c}+8S_{\rm m}, \label{eq:quadR2}\\
		R_{\mu\nu}R^{\mu\nu} &= 2S_{\rm d}+2S_{\rm c}, \label{eq:quadRic}\\
		R_{\mu\nu\rho\sigma}R^{\mu\nu\rho\sigma} &= 4S_{\rm d}, \label{eq:quadRiem}\\
		\cG \equiv R^2-4R_{\mu\nu}R^{\mu\nu}+R_{\mu\nu\rho\sigma}R^{\mu\nu\rho\sigma} &= 8S_{\rm m}, \label{eq:quadGB}
	\end{align}
\end{subequations}
so that the three quadratic invariants are three independent combinations of the three graphs. In particular, the Gauss-Bonnet density $\cG$ is the combination in which the double edges and the corners cancel, and none of its terms uses the same direction twice.

\looseness=-1 And why should this matter? Recall that the accelerations of the scale factors appear only in the three time edges, so that any two of them meet at the vertex $0$. A graph with a double time edge, or with a corner at the vertex $0$, is thus quadratic in the accelerations, and \Cref{sec:hessian} will show that this is precisely what brings fourth derivatives into the field equations. A perfect matching, instead, contains exactly one time edge and is harmless. This was actually to be expected. The Gauss-Bonnet density is the four-dimensional counterpart of the Gaussian curvature that enters the Gauss-Bonnet theorem for surfaces, and it can be written with the totally antisymmetric symbol, which forbids any direction from appearing twice \cite{Lovelock:1971yv}. The same holds for every Lovelock density, as follows from the familiar fact that no index can appear twice in the generalized Kronecker delta that defines them \cite{Pavluchenko:2009wn}. The advantage of the graph is that the same reasoning can be applied to any other density, and the only question is then how the graphs of a given density are distributed over the four vertices.

\looseness=-1 To answer this, we can prove a very useful lemma, which will be used repeatedly in what follows. Notice that, in the expressions \labelcref{eq:invariants,eq:quadgraphs}, the time label enjoys no privilege over the spatial ones, since relabeling the vertices, e.g., exchanging $0$ and $1$, leaves them unchanged. This is somewhat surprising for a Lorentzian metric, in which time is singled out by a sign, and one may wonder whether it is an accident of these simple invariants. The lemma below shows that it is not. The idea is that a curvature invariant can only tell time apart from space through the minus sign that the metric gives to the time direction. If these minus signs cancel, time becomes just one more label, and, as we shall see, they always do.
\begin{lemma}
	\label{lem:symmetry}
	On the Bianchi I metric \labelcref{eq:BI}, every scalar built polynomially from the metric and the Riemann tensor, without covariant derivatives, is a polynomial in the six eigenvalues \labelcref{eq:eigen} that is invariant under the $24$ permutations of the frame labels $0,1,2,3$.
\end{lemma}
\begin{proof}
	In the orthonormal frame, indices are lowered and raised with the Minkowski metric $\eta_{ab}={\rm diag}(-1,1,1,1)$, as in special relativity, since the components of the metric in this frame are $\eta_{ab}$ by construction. Lowering the indices of the eigenvalues \labelcref{eq:eigen}, the only non-vanishing components of the curvature are
	\begin{equation}
		R_{abab} = -R_{abba} = \eta_{aa}\eta_{bb}\,\lambda_{ab},
		\label{eq:frame}
	\end{equation}
	for each pair of different labels $a$ and $b$, with no sum over repeated labels, together with those related to them by the symmetries of the Riemann tensor. We first see how the signs cancel in the simplest example. By \labelcref{eq:frame}, $R_{0101}=-\lambda_{01}$, while $R_{1212}=\lambda_{12}$. In the square of the Riemann tensor, the term with $ab=cd=01$ contains $R_{0101}$ twice, which gives $(-\lambda_{01})^2$, and the four contractions give $\eta^{00}\eta^{11}\eta^{00}\eta^{11}=1$. In other words, the two minus signs of the prefactors cancel among themselves, as do the two of the contractions, so that $\lambda_{01}^2$ enters exactly as $\lambda_{12}^2$ does.

	\displaywidowpenalty=10000 The general argument is the same counting. An invariant of order $n$ is a sum over the frame labels of products of $n$ factors \labelcref{eq:frame}, whose $4n$ slots are contracted in pairs with $\eta^{ab}$. The two slots of such a pair carry the same label $c$, since $\eta^{ab}$ is diagonal, and they contribute a factor $\eta^{cc}$. Each factor \labelcref{eq:frame} has two slots with the label $a$ and two with a different label $b$. In each term of the sum, let $N_0$ be the number of factors that contain the label $0$. These factors carry the sign $(-1)^{N_0}$ in their prefactors $\eta_{aa}\eta_{bb}$, and their $2N_0$ slots with the label $0$ are contracted among themselves, in $N_0$ pairs, which carry the sign $(-1)^{N_0}$ of the contractions. If we call $l_k$ and $m_k$ the two labels of the $k$-th factor, the signs of a term thus multiply to
	\begin{equation}
		\underbrace{\prod_{k=1}^{n}\eta_{l_kl_k}\eta_{m_km_k}}_{\text{prefactors}}\ \underbrace{\prod_{\text{pairs}}\eta^{cc}}_{\text{contractions}} = (-1)^{N_0}\,(-1)^{N_0} = 1 .
		\label{eq:signcount}
	\end{equation}
	In other words, the two signs cancel, and the invariant is thus the same sum with $\eta$ replaced by $\delta$, as in Euclidean signature. In that sum, renaming the labels with a permutation $\sigma$ changes nothing, because every label is summed over its four values, while it replaces $\lambda_{ab}$ by $\lambda_{\sigma(a)\sigma(b)}$. Lastly, contractions with one Levi-Civita tensor are not covered by this argument, but they nevertheless vanish on \labelcref{eq:BI}, because they change sign under the reflection of one axis, which we saw to be an isometry.
\end{proof}

In the language of graphs, \Cref{lem:symmetry} means that an invariant does not change when the vertices are relabeled, so that it contains each graph together with all its relabelings, with a common coefficient, as in \labelcref{eq:quadgraphs}. An invariant of order $n$ is therefore fixed by one number for each shape of graph with $n$ edges, and what happens at the vertex $0$ \mbox{happens at every other vertex.}

Polynomials of this kind are well known in invariant theory, where they are called invariants of weighted graphs \cite{Thiery:2000}, and for four vertices their basis, formed by the sums of a graph over its relabelings, was described completely in \cite{Aslaksen:1996}. The three graphs with two edges and the six with three, shown in \Cref{fig:graph}, match the numbers of independent quadratic and cubic invariants on Bianchi I (see \labelcref{eq:quadgraphs} and \Cref{app:cubic}), and nothing is lost by thinking in terms of graphs. Graphs have also been used to organize the curvature invariants in a different manner, with the tensors as vertices and the contracted indices as lines \cite{Ichinose:1993rf}. In our case, the graph is drawn on the frame labels, and it is useful because the curvature operator of \labelcref{eq:BI} is diagonal.

\subsection{The acceleration Hessian}
\label{sec:hessian}

Now that the algebraic machinery is in place, the next question is how the order of the field equations can be read from a density written in terms of the edges. The densities $\cL$ that we have in mind are built from the metric and the Riemann tensor, without covariant derivatives of the curvature, as in \cite{Moreno:2023arp}, and this is the class to which the Lovelock, quasitopological and cosmological gravities belong. Densities with covariant derivatives of the curvature such as $R\,\Box R$ would bring fourth derivatives of the scale factors into the Lagrangian, and third ones even after an integration by parts. Since no theory studied here contains such terms, we leave them aside.

On \labelcref{eq:BI}, every such density depends only on time through the edges. Once the spatial volume has been factored out, since it is a constant, the action reduces to an integral over time. Since $\sqrt{-g}=\cN a_1a_2a_3$, what is left is the Lagrangian of a mechanical system whose coordinates are the lapse and the three scale factors,
\begin{equation}
	L_{\rm BI} \equiv \cN a_1a_2a_3\,\cL\big|_{\rm BI},
	\label{eq:LBI}
\end{equation}
which is often called the minisuperspace Lagrangian and was used on Bianchi I backgrounds for the cubic theory of geometric inflation in \cite{BeltranJimenez:2020lee}. Here and in what follows, a roman $L$ denotes a Lagrangian of these coordinates, and a calligraphic $\cL$ a scalar density. Keep in mind that varying \labelcref{eq:LBI} instead of the full action is a shortcut that is not valid for every ansatz, since imposing a symmetry before varying the action can lose equations or give wrong ones. For Bianchi I, however, it is valid, as a consequence of the so-called principle of symmetric criticality, provided that the lapse is kept. We refer the reader to \cite{Fels:2001rv} for further details. The equation of $\cN$ is then the Hamiltonian constraint, which would be lost if we set $\cN=1$ before varying (on FLRW, this constraint is \mbox{the first Friedmann equation).}

The Lagrangian \labelcref{eq:LBI} depends on the scale factors and on their first and second derivatives, the latter entering only through the time edges. Its Euler-Lagrange equations are therefore those of a mechanical Lagrangian $L(q,\dot q,\ddot q)$,
\begin{equation}
	\frac{\partial L}{\partial q}-\frac{d}{dt}\frac{\partial L}{\partial\dot q}+\frac{d^2}{dt^2}\frac{\partial L}{\partial\ddot q} = 0 ,
	\label{eq:EL}
\end{equation}
and the last term is the only one in which fourth derivatives can appear.\footnote{The simplest example is a single coordinate $q$ with $L=\mu\,\ddot q^2/2$, for which \labelcref{eq:EL} gives $\mu\,q^{(4)}=0$. A Lagrangian that is linear in $\ddot q$, such as $L=-q\ddot q$, gives instead a second-order equation, since it differs from $\dot q^2$ by a total derivative.} Expanding it, one finds that the coefficient of $a_j^{(4)}$ in the equation of $a_i$ is the matrix of second derivatives of $L_{\rm BI}$ with respect to the accelerations. We shall call this matrix the \textbf{acceleration Hessian}. Since $\ddot a_i$ enters only the edge $\lambda_{0i}$, through the term $\ddot a_i/(\cN^2a_i)$ of \labelcref{eq:eigen}, the chain rule gives
\begin{equation}
	\cH_{ij} \equiv \frac{\partial^2L_{\rm BI}}{\partial\ddot a_i\,\partial\ddot a_j} = \frac{a_1a_2a_3}{\cN^3a_ia_j}\,\frac{\partial^2\cL}{\partial\lambda_{0i}\,\partial\lambda_{0j}} .
	\label{eq:hessian}
\end{equation}
Where this matrix is invertible, the equations can be solved for the fourth derivatives, and they are genuinely of fourth order (the reader may think of $\cH_{ij}$ as a kinetic matrix for the accelerations). Since $\cH_{ij}$ is the coefficient of the fourth derivatives, second-order equations on Bianchi I require it to vanish identically. This condition is necessary but not sufficient, as a Lagrangian that is linear in the accelerations can still give third derivatives, unless the derivatives of the coefficients of the accelerations with respect to the velocities are symmetric \cite{Motohashi:2016ftl}. This second condition holds automatically for a single variable, and the Hessian is all we shall need until \Cref{sec:nonpoly}.

At this point, two remarks will make our life easier: the first one is that the prefactor of \labelcref{eq:hessian} plays no role, neither in this condition nor in the signs of the matrix. This is because $\cH_{ij}$ differs from $\partial^2\cL/\partial\lambda_{0i}\partial\lambda_{0j}$ only by the overall factor $\sqrt{-g}$ and by a factor $1/(\cN^2a_i)$ for each index, i.e., by a rescaling of the accelerations, and rescaling the variables of a quadratic form by positive numbers does not change the signs that it takes. Both matrices therefore have the same rank and the same numbers of positive and negative eigenvalues, and we can work with the latter, which depends on the edges alone. The second remark is that the lapse enters \labelcref{eq:hessian} both through the prefactor, as $\cN^{-3}$, and through $\cN$ and $\dot\cN$ in the edges. The factor $\cN^{-3}$ never vanishes, and the condition $\cH_{ij}=0$ is required for all the values that the edges can take, so that it does not depend on the choice of the lapse. Because of this, we set $\cN=1$ from now on (i.e., we use the cosmic time) whenever the equation of the lapse is not needed.

For the sake of completeness, it is worth mentioning that this matrix may be familiar from the construction of degenerate higher-order theories \cite{Langlois:2015cwa}. There, the degeneracy of a suitable kinetic matrix that contains this one generates constraints that can remove the extra modes. A vanishing determinant is not enough in general, however, since the constraints must be numerous enough to remove all of them \cite{Motohashi:2016ftl}. Here we ask instead for the stronger condition that the whole matrix vanish. For the same reason, the rank of $\cH_{ij}$ counts the combinations of the scale factors whose equations are of fourth order, but not necessarily the extra d.o.f. that survive the constraints. In what follows, we call extra modes these combinations, and we count the physical ones from the linearized equations where it matters, namely for the cubic family of \Cref{sec:instability}.

With this caveat in mind, we can sum up what we have learned so far. \Cref{lem:symmetry} tells us that, on Bianchi I, any polynomial density is a symmetric polynomial in the six edges, and \labelcref{eq:hessian} that the order of its equations is decided by its second derivatives with respect to the three time edges. The question of the order of the equations thus reduces to the way in which a symmetric polynomial depends on three of its six variables.

\subsection{Second-order equations on Bianchi I}
\label{sec:secondorder}

We now put this criterion to work, starting from the lowest orders, where everything can be done by hand. The most general density quadratic in the curvature is
\begin{equation}
	\cL_2 = b_1R^2+b_2R_{\mu\nu}R^{\mu\nu}+b_3R_{\mu\nu\rho\sigma}R^{\mu\nu\rho\sigma},
	\label{eq:quadraticL}
\end{equation}
where $b_1$, $b_2$ and $b_3$ are real couplings. By \labelcref{eq:quadgraphs}, its value on Bianchi I is a combination of the three quadratic graphs,
\begin{equation}
	\cL_2\big|_{\rm BI} = \left(4b_1+2b_2+4b_3\right)S_{\rm d}+\left(8b_1+2b_2\right)S_{\rm c}+8b_1S_{\rm m} .
	\label{eq:L2graphs}
\end{equation}
We now take two derivatives with respect to the time edges. Only the graphs that contain two of them survive, i.e., the double time edges, $\lambda_{0k}^2$, and the corners at the vertex $0$, $\lambda_{0k}\lambda_{0l}$. A perfect matching, $\lambda_{0i}\lambda_{jk}$, or a corner at a spatial vertex, $\lambda_{0k}\lambda_{kl}$, contains a single time edge and does not survive the second derivative. This is the only case in which the whole computation fits in a few lines, so we write it out while we still can. Step by step, we find
\begin{subequations}
	\label{eq:quadraticHessian}
	
	\begin{align}
		\cL_2\big|_{\rm BI} &= \left(4b_1+2b_2+4b_3\right)\sum_k\lambda_{0k}^2+\left(8b_1+2b_2\right)\sum_{k<l}\lambda_{0k}\lambda_{0l} \nonumber\\ \displaybreak[2]
		&\quad+\sum_k\lambda_{0k}\left[\left(8b_1+2b_2\right)\left(\lambda_{kl}+\lambda_{km}\right)+8b_1\lambda_{lm}\right] \nonumber\\
		&\quad+\left(4b_1+2b_2+4b_3\right)\sum_{k<l}\lambda_{kl}^2+\left(8b_1+2b_2\right)\left(\lambda_{12}\lambda_{13}+\lambda_{12}\lambda_{23}+\lambda_{13}\lambda_{23}\right), \label{eq:quadstepA}\\ \displaybreak[1]
		\frac{\partial\cL_2}{\partial\lambda_{0i}} &= 2\left(4b_1+2b_2+4b_3\right)\lambda_{0i}+\left(8b_1+2b_2\right)\bigg(\sum_{l\neq i}\lambda_{0l}+\lambda_{ij}+\lambda_{ik}\bigg)+8b_1\lambda_{jk}, \label{eq:quadstepB}\\
		\frac{\partial^2\cL_2}{\partial\lambda_{0i}\,\partial\lambda_{0j}} &= 2\left(4b_1+2b_2+4b_3\right)\delta_{ij}+\left(8b_1+2b_2\right)\left(1-\delta_{ij}\right), \label{eq:quadstepC}
	\end{align}
\end{subequations}
where $l$ and $m$ in the second line of \labelcref{eq:quadstepA} are the two labels different from $k$. In \labelcref{eq:quadstepB}, and in the rest of this paper whenever they appear together, $i$, $j$ and $k$ are the three different spatial labels. The double time edges give the diagonal entries and the corners at the vertex $0$ the off-diagonal ones, and the acceleration Hessian \labelcref{eq:hessian} vanishes if and only if
\begin{equation}
	b_2 = -4b_1, \qquad b_3 = b_1 ,
	\label{eq:quadraticA}
\end{equation}
i.e., for the Gauss-Bonnet density alone. For this density, the minisuperspace Lagrangian is even a total derivative. We see this by inserting \labelcref{eq:eigen} into \labelcref{eq:quadGB}. Each perfect matching then becomes the product of $\frac{d}{dt}(\dot a_i/\cN)$ by $\dot a_j\dot a_k/\cN^2$, and the three of them add up to
\begin{equation}
	\cN a_1a_2a_3\,\cG = \frac{d}{dt}\left(\frac{8\,\dot a_1\dot a_2\dot a_3}{\cN^3}\right)
	\label{eq:quadraticB}
\end{equation}
for any lapse, which we keep here because its equation is needed as well. Hence, $\cG$ contributes neither to the equations of the scale factors nor to the Hamiltonian constraint, i.e., it does not contribute to the equations at all in four dimensions \cite{Lovelock:1971yv}.

At the next order, there are eight cubic invariants, independent in general dimension,
\begin{equation}
	\begin{aligned}
		\left(I_1,\ldots,I_8\right) = \Big(&R^3,\ R\,R_{\mu\nu}R^{\mu\nu},\ R\indices{_{\mu}^{\nu}}R\indices{_{\nu}^{\rho}}R\indices{_{\rho}^{\mu}},\ R\,R_{\mu\nu\rho\sigma}R^{\mu\nu\rho\sigma},\ R_{\mu\nu}R_{\rho\sigma}R^{\mu\rho\nu\sigma}, \\
		&R_{\mu\nu}R\indices{^{\mu}_{\rho\sigma\xi}}R^{\nu\rho\sigma\xi},\ R\indices{_{\mu\nu}^{\rho\sigma}}R\indices{_{\rho\sigma}^{\xi\tau}}R\indices{_{\xi\tau}^{\mu\nu}},\ R\indices{_{\mu}^{\rho}_{\nu}^{\sigma}}R\indices{_{\rho}^{\xi}_{\sigma}^{\tau}}R\indices{_{\xi}^{\mu}_{\tau}^{\nu}}\Big),
	\end{aligned}
	\label{eq:basis}
\end{equation}
and the general cubic density reads
\begin{equation}
	\cL_3 = \sum_{k=1}^{8}c_kI_k ,
	\label{eq:L3}
\end{equation}
where $c_1,\ldots,c_8$ are again real couplings. The steps are the same as for \labelcref{eq:quadraticL}, and the graph picture already tells us what to expect. Three edges cannot avoid each other on four vertices. Every cubic graph of \Cref{fig:graph} therefore either repeats an edge or contains two edges that touch. By \Cref{lem:symmetry}, each of them comes with all its relabelings, and among these there is always one with a double time edge or a corner at the vertex $0$, which the Hessian detects. The only way out is that all six graphs have vanishing coefficients, i.e., that $\cL_3$ vanishes on Bianchi I. The explicit computation confirms it, and it follows the same steps as in the quadratic case. Writing each $I_k$ as a combination of the six cubic graphs gives the analogue of \labelcref{eq:L2graphs}, and taking two derivatives with respect to the time edges gives that of \labelcref{eq:quadraticHessian}. Both are written out in \Cref{app:cubic}. The only new feature is that the second derivatives are no longer constants, as in \labelcref{eq:quadstepC}, but linear in the edges, and in each entry every graph comes with edges of its own. The triple time edge $\lambda_{0i}^3$, for instance, is the only graph that gives a term proportional to $\lambda_{0i}$ on the diagonal. These edges can take independent values, since the accelerations enter only the time edges, and the three products $H_iH_j$ that form the space edges determine the three Hubble rates up to an overall sign. The Hessian therefore vanishes on every Bianchi I background only if each graph has a vanishing coefficient. This gives one linear condition on the couplings per graph, the analogue of \labelcref{eq:quadraticA}, and the six conditions fix $c_1,\ldots,c_5$ and $c_7$ in terms of $c_6$ and $c_8$, as shown in \Cref{app:cubic}. Inserted into \labelcref{eq:L3}, they leave the densities
\begin{subequations}
	\label{eq:cubicTrivial}
	\begin{align}
		\cL_3 &= c_6\,\cV_1+c_8\,\cV_2, \label{eq:cubicTrivialL}\\
		\cV_1 &= -\tfrac{1}{4}I_1+2I_2-2I_3-\tfrac{1}{4}I_4-2I_5+I_6, \label{eq:V1}\\
		\cV_2 &= \tfrac{5}{8}I_1-\tfrac{9}{2}I_2+4I_3+\tfrac{3}{8}I_4+3I_5-\tfrac{1}{2}I_7+I_8 . \label{eq:V2}
	\end{align}
\end{subequations}
There is thus a single family, with two parameters, made of all the combinations of two densities, $\cV_1$ and $\cV_2$.

Let us pause for a moment and compare this with the quadratic case. There, the conditions \labelcref{eq:quadraticA} removed the double edges and the corners, but not the perfect matchings, so that the Gauss-Bonnet density is different from zero on Bianchi I, and only \labelcref{eq:quadraticB} showed that it does not contribute to the equations. Here, no graph survives, and the minisuperspace Lagrangians of $\cV_1$ and $\cV_2$ are thus zero, while that of $\cG$ is only a total derivative. One may then suspect that $\cV_1$ and $\cV_2$ themselves vanish for every four-dimensional metric, and they actually do! As shown in \Cref{app:cubic}, $\cV_1$ is half the contraction of the Ricci tensor with the tensor that the Gauss-Bonnet density adds to the field equations, and this tensor is zero in four dimensions, as recalled after \labelcref{eq:quadraticB}. The combination $3\cV_1+\cV_2$ is instead proportional to the cubic Lovelock density \cite{Pavluchenko:2009wn}, which vanishes below six dimensions \cite{Lovelock:1971yv}.

In what follows, we refer to \labelcref{eq:cubicTrivial} as the \textbf{trivial family}, and the take-home message of this calculation is that no cubic density that is non-trivial on Bianchi I has second-order equations there. Actually, it turns out that this pattern holds at any order, as the following proposition shows. Its proof is nothing but the argument above for cubic graphs, made general with \Cref{lem:symmetry}.
\begin{proposition}
	\label{prop:lovelock}
	Let $\cL$ be a polynomial in the Riemann tensor and the metric, and let $P\equiv\cL|_{\rm BI}$ be its value on \labelcref{eq:BI} as a polynomial in the six edges. Then
	\begin{equation}
		\frac{\partial^2P}{\partial\lambda_{0i}\,\partial\lambda_{0j}} = 0 \quad \text{for all } i,j \qquad\Longrightarrow\qquad P = p_0+p_1R+p_2\,\cG ,
		\label{eq:proposition}
	\end{equation}
	for some constants $p_0$, $p_1$ and $p_2$.
\end{proposition}
\begin{proof}
	The idea of the proof is that the permutation symmetry spreads what we know about the vertex $0$ to the other three vertices. To begin with, the six edges are independent variables on an open set of Bianchi I configurations, since the time edges are fixed by the accelerations and the space edges take any values with positive product. This follows from solving \labelcref{eq:eigen} for the squared Hubble rates in terms of $\lambda_{12}$, $\lambda_{13}$ and $\lambda_{23}$, which gives
	\begin{equation}
		H_1^2 = \frac{\lambda_{12}\lambda_{13}}{\lambda_{23}}
		\label{eq:Hfromedges}
	\end{equation}
	and its permutations. The left-hand side of \labelcref{eq:proposition} is therefore a polynomial identity. It states that $P$ is affine in the three edges at the vertex $0$,
	\begin{equation}
		P = P_0+\sum_{i=1}^{3}\lambda_{0i}\,P_i ,
		\label{eq:affine}
	\end{equation}
	with $P_0$ and $P_i$ independent of the time edges, i.e., that none of its monomials contains a double time edge or a corner at the vertex $0$. By \Cref{lem:symmetry}, $P$ is symmetric, and some permutation sends the vertex $0$ to any other vertex, so that $P$ is affine in the three edges at every vertex. Consequently, no monomial of $P$ contains the square of an edge, nor two edges with a common vertex. A set of edges without common vertices is a matching, and on four vertices a matching has at most two edges. What is left is a constant, the sum of all the edges and the sum of the three perfect matchings, with symmetric coefficients,
	\begin{equation}
		P = q_0+q_1\sum_{a<b}\lambda_{ab}+q_2\,S_{\rm m} .
		\label{eq:Pmatchings}
	\end{equation}
	Since the two sums are $R/2$ and $\cG/8$ by \labelcref{eq:invR,eq:quadGB}, the constants of \labelcref{eq:proposition} are $p_0=q_0$, $p_1=q_1/2$ and $p_2=q_2/8$.
\end{proof}

A density with second-order equations on every Bianchi I background therefore has, on those backgrounds, the dynamics of GR with a cosmological constant. How does \Cref{prop:lovelock} compare with the theorem of Lovelock \cite{Lovelock:1971yv}? The latter asks for second-order equations on every background, while \Cref{prop:lovelock} asks for them only on Bianchi I, a family of spacetimes described by four functions of time. Such a weak requirement could have left room for many new theories, and yet, on these backgrounds, the density still has to coincide with a Lovelock density. The homogeneous sector is thus very rigid, and we shall exploit this rigidity in what follows. The converse statement, namely that the Lovelock densities are linear in the accelerations on Bianchi I, was actually already known from \cite{Pavluchenko:2009wn}.

Concerning the scope of \Cref{prop:lovelock}, it is set by two assumptions of its proof. The first one is that the three scale factors are different, since only then are the six edges independent. With two equal scale factors, there are fewer independent variables, and theories with second-order equations on such backgrounds do exist. In five and more dimensions, a subclass of the quasitopological gravities has first-order equations on static planar configurations, whose black-hole interiors are of this type \cite{Caceres:2024edr}. In four dimensions, we find no polynomial density with this property up to cubic order, since, when the computations of this section are repeated with two equal scale factors, the Hessian still vanishes only for the Gauss-Bonnet density and for the trivial family \labelcref{eq:cubicTrivial}, as shown in \Cref{app:cubic}. Examples of theories that do have it are the non-polynomial ones that we study in \Cref{sec:nonpoly}. The second assumption is the dimension. In $D$ dimensions, there are $D-1$ Hubble rates and $(D-1)(D-2)/2$ space edges, whose numbers coincide only for $D=4$. In more dimensions, the space edges are thus no longer independent, so that the proof does not \mbox{extend as it stands.}

For our purposes, the relevant consequence of \Cref{prop:lovelock} is that every polynomial cosmological gravity that does not reduce to the Lovelock densities on Bianchi I has fourth-order equations there. What remains to be understood is how its extra modes behave close to FLRW, which is the \mbox{subject of the next section.}

\section{Cosmological gravities near isotropy}
\label{sec:nearIso}

Let us now switch gears. So far, we have treated all the Bianchi I backgrounds on the same footing, and we have learned that the extra modes are generically there. A cosmological gravity, on the other hand, is defined by what happens on FLRW, and it is near these backgrounds that its extra modes matter in practice. After all, in GR, the anisotropies of an expanding homogeneous universe decay in the presence of a positive cosmological constant \cite{Wald:1983ky}, as during an inflationary phase. This is why we now focus on the Bianchi I backgrounds that are close to isotropy. Note, however, that we never leave Bianchi I. FLRW is simply the point of it at which the three Hubble rates \labelcref{eq:hubble} coincide, and we expand around it in the size of the anisotropy, which we keep small but different from zero. The tools of \Cref{sec:setup} thus remain at our disposal, and we still need them. The kinetic terms of the anisotropies are second derivatives of the Lagrangian along the anisotropic directions, so they can only be computed from its form on the whole of Bianchi I. The plan is therefore as follows. To begin with, we need these second derivatives on FLRW itself, which will already split the cosmological gravities into two branches. Only then can we take a small step away from isotropy and see what the permutation symmetry alone has to say there. Finally, we look for the cubic theories to which all this applies.

\subsection{The Hessian on FLRW and the two branches}
\label{sec:tensor}

On FLRW, the graph of \Cref{fig:graph} becomes as symmetric as it can be, since the three time edges take a common value, and so do the three space edges. We denote them by
\begin{equation}
	\lambda_{0i}\big|_{\rm FLRW} = X \equiv \frac{\ddot a}{a}, \qquad \lambda_{ij}\big|_{\rm FLRW} = Y \equiv H^2 ,
	\label{eq:XY}
\end{equation}
where $a$ is the common scale factor and $H$ the common value of the Hubble rates \labelcref{eq:hubble}. The letters $X$ and $Y$ simply remind us of the two kinds of edges, and they allow us to write the value of any density on FLRW, $\cL|_{\rm FLRW}$, as a function of two variables. On FLRW, the only acceleration is $\ddot a$, and it enters only through $X$. By the argument of \Cref{sec:hessian}, the Friedmann equations of a density are thus of second order if and only if the second derivative of $\cL|_{\rm FLRW}$ with respect to $X$ vanishes, i.e., $\cL|_{\rm FLRW}$ is affine in $X$, which is Proposition 4 of \cite{Moreno:2023arp} written in our variables. This is the defining property of the cosmological gravities.

\looseness=-1 Before going further, let us check that the graph language recovers what is known on FLRW. By \labelcref{eq:XY}, the three quadratic graph sums \labelcref{eq:graphsums} become $S_{\rm d}=3(X^2+Y^2)$, $S_{\rm c}=3(X+Y)^2$ and $S_{\rm m}=3XY$ on FLRW, and the six cubic ones become homogeneous cubic polynomials in $X$ and $Y$, for which we refer to \Cref{app:cubic}, since they are significantly longer in that case. The densities \labelcref{eq:L2graphs,eq:L3} then read
\begin{subequations}
	\label{eq:FLRWpoly}
	\begin{align}
		\cL_2\big|_{\rm FLRW} &= 12\left(3b_1+b_2+b_3\right)\left(X^2+Y^2\right)+12\left(6b_1+b_2\right)XY, \label{eq:FLRWquad}\\
		\cL_3\big|_{\rm FLRW} &= f_3X^3+f_2X^2Y+f_1XY^2+f_0Y^3, \label{eq:FLRW}
	\end{align}
\end{subequations}
where the coefficients $f_n$ of the cubic one are linear combinations of the couplings, given in the same appendix as well. Since $\cL|_{\rm FLRW}$ must be affine in $X$, at quadratic order the term $X^2$ has to cancel, which happens only if $3b_1+b_2+b_3=0$. This condition leaves the Gauss-Bonnet density and the square of the Weyl tensor, which vanishes on FLRW, since FLRW is conformally flat. At cubic order, the same condition removes $X^3$ and $X^2Y$, i.e., $f_3=f_2=0$. One then finds that $f_1=-3f_0$, since at $X=Y$ all six edges are equal, and the permutation symmetry then gives the same derivative of $\cL|_{\rm FLRW}$ with respect to $X$ and to $Y$, and a single FLRW density survives,
\begin{equation}
	\cL_3\big|_{\rm FLRW} \propto Y^2\left(3X-Y\right),
	\label{eq:FLRWb}
\end{equation}
which is precisely the cubic cosmological gravity found in \cite{Arciniega:2018fxj,Moreno:2023arp}. The graph language thus passes this first test, and it is actually reassuring that a formalism designed for anisotropic backgrounds, in which the time edges and the space edges are treated democratically, recovers these known results in a couple of lines.

The function $\cL|_{\rm FLRW}$ has served us well so far, but it only sees the three axes expanding together, and it has nothing to say about the anisotropies. For those, we need the acceleration Hessian on FLRW. By isotropy, the matrix of second derivatives of a density $\cL$ of any order with respect to the time edges can only have one value on its diagonal and one off it (think of the distances between the three corners of an equilateral triangle, which form a matrix with zeros on the diagonal and a single value off it). Calling them $\chi_{\rm d}$ and $\chi_{\rm o}$, respectively, we can write
\begin{equation}
	\frac{\partial^2\cL}{\partial\lambda_{0i}\,\partial\lambda_{0j}}\bigg|_{\rm FLRW} = \chi_{\rm o}+\left(\chi_{\rm d}-\chi_{\rm o}\right)\delta_{ij} .
	\label{eq:twoentries}
\end{equation}
To see what these two numbers mean, it is convenient to replace the scale factors by variables adapted to isotropy. These are the so-called Misner variables \cite{Misner:1969hg}, which, up to a relabeling of the axes, read
\begin{equation}
	a_i = e^{\alpha+\psi_i}, \qquad \psi_1 = -2\psi_+, \qquad \psi_2 = \psi_++\sqrt{3}\,\psi_-, \qquad \psi_3 = \psi_+-\sqrt{3}\,\psi_-,
	\label{eq:misner}
\end{equation}
in which $\alpha$ describes the volume, $a_1a_2a_3=e^{3\alpha}$, and $\psi_\pm$ the two anisotropies, since $\sum_i\psi_i=0$. In these variables, the Hubble rates are $H_i=\dot\alpha+\dot\psi_i$, so that their mean, $\dot\alpha$, reduces to $H$ on FLRW, and we keep the name $H=\dot\alpha$ for it on Bianchi I as well. By \labelcref{eq:eigen,eq:hubble}, the edges depend only on the derivatives of $\alpha$ and $\psi_\pm$, not on these variables themselves. For instance, the Ricci scalar \labelcref{eq:invR} becomes the first expression below, since $\sum_i\dot\psi_i=0$ and $\sum_i\dot\psi_i^2=6(\dot\psi_+^2+\dot\psi_-^2)$, and an integration by parts of the term with $\ddot\alpha$ gives the second one, up to a total derivative that does not contribute to the equations of motion and that we indicate with $\simeq$,
\begin{subequations}
	\label{eq:LGRall}
	\begin{align}
		 R &= 6\ddot\alpha+12\dot\alpha^2+6\left(\dot\psi_+^2+\dot\psi_-^2\right), \label{eq:RMisner}\\
		a_1a_2a_3\,R &\simeq -6\,e^{3\alpha}\left(\dot\alpha^2-\dot\psi_+^2-\dot\psi_-^2\right). \label{eq:LGR}
	\end{align}
\end{subequations}
In \labelcref{eq:LGR}, the anisotropies have kinetic terms of the healthy sign, opposite to that of the volume. We call $\cK$ the matrix of second derivatives of $L_{\rm BI}$ with respect to $(\ddot\alpha,\ddot\psi_+,\ddot\psi_-)$, i.e., the acceleration Hessian written in these variables, and we shall refer to it as the \textbf{kinetic matrix}. In terms of $\alpha$ and $\psi_i$, the three time edges of the graph take the form
\begin{equation}
	\lambda_{0i} = \ddot\alpha+\ddot\psi_i+\left(\dot\alpha+\dot\psi_i\right)^2 ,
	\label{eq:lambdaMisner}
\end{equation}
and they are linear in the accelerations. The chain rule then gives
\begin{equation}
	\cK_{AB} = e^{3\alpha}\sum_{i,j}\frac{\partial\lambda_{0i}}{\partial\ddot q^A}\,\frac{\partial\lambda_{0j}}{\partial\ddot q^B}\,\frac{\partial^2\cL}{\partial\lambda_{0i}\,\partial\lambda_{0j}}, \qquad q^A=\left(\alpha,\psi_+,\psi_-\right),
	\label{eq:Kchain}
\end{equation}
where, by \labelcref{eq:lambdaMisner},
\begin{equation}
	\frac{\partial\lambda_{0i}}{\partial\ddot\alpha} = 1, \qquad \frac{\partial\lambda_{0i}}{\partial\ddot\psi_\pm} = \frac{\partial\psi_i}{\partial\psi_\pm} .
	\label{eq:dlambda}
\end{equation}
By \labelcref{eq:misner}, the coefficients $\partial\psi_i/\partial\psi_\pm$ add up to zero over $i$, their squares add up to six, and the products of the coefficients of $\psi_+$ and $\psi_-$ add up to zero. When we insert \labelcref{eq:twoentries} into \labelcref{eq:Kchain}, the first property removes the entries that mix $\alpha$ with $\psi_\pm$, as well as the contribution of $\chi_{\rm o}$ to the anisotropic block, and the other two make this block diagonal, so that on FLRW
\begin{equation}
	\cK\big|_{\rm FLRW} = e^{3\alpha}\,{\rm diag}\Big(3\left(\chi_{\rm d}+2\chi_{\rm o}\right),\ 6\left(\chi_{\rm d}-\chi_{\rm o}\right),\ 6\left(\chi_{\rm d}-\chi_{\rm o}\right)\Big) .
	\label{eq:Kflrw}
\end{equation}
\input{figures/misner-cell.tex}
By \labelcref{eq:dlambda}, $\ddot\alpha$ moves the three time edges together, as illustrated in \Cref{fig:misner-cell}, so the volume entry is $e^{3\alpha}$ times the sum of all nine entries of \labelcref{eq:twoentries}. On FLRW, changing $X$ does the same, and this sum is therefore
\begin{equation}
	\frac{d^2\cL|_{\rm FLRW}}{dX^2} = \sum_{i,j}\frac{\partial^2\cL}{\partial\lambda_{0i}\,\partial\lambda_{0j}}\bigg|_{\rm FLRW} = 3\left(\chi_{\rm d}+2\chi_{\rm o}\right) .
	\label{eq:volumeEntry}
\end{equation}
For every cosmological gravity, this vanishes by the defining property stated after \labelcref{eq:XY}, so that $\chi_{\rm d}+2\chi_{\rm o}=0$. The other two are the coefficients of the terms quadratic in the accelerations of the anisotropies, $\ddot\psi_\pm^2$, and nothing in the definition of a cosmological gravity constrains them, since $\ddot\psi_\pm$ move the time edges apart, by amounts that add up to zero, and $\cL|_{\rm FLRW}$ does not see such changes. The cosmological gravities therefore split into two branches according to the value of the single number $\chi_{\rm d}-\chi_{\rm o}$.
\begin{itemize}
	\item In the \textbf{first branch}, $\chi_{\rm d}-\chi_{\rm o}$ does not vanish identically, and the anisotropies obey fourth-order equations already on the FLRW backgrounds where it is different from zero. Each of them then carries an extra mode, and, as for the oscillator of Pais and Uhlenbeck,\footnote{\label{fn:PU}This oscillator \cite{Pais:1950za} is a single variable $q$ with $L=\dot q^2/2+\mu\,\ddot q^2/2$. Its frequencies obey $\omega^2(1+\mu\,\omega^2)=0$, so that, besides the original mode, there is an extra one, with $\omega^2=-1/\mu$. It is a ghost for either sign of $\mu$ \cite{Woodard:2015zca}, so that flipping the sign only changes the way in which the ghost misbehaves: it oscillates when $\mu<0$ and grows exponentially when $\mu>0$.} the original mode and the extra one have kinetic terms of opposite signs, so that one of the two is a ghost. The Weyl-squared density, i.e., \labelcref{eq:quadraticL} with $b_1=1/3$, $b_2=-2$ and $b_3=1$, is the simplest example of this branch, since \labelcref{eq:quadstepC} gives $\chi_{\rm d}=8/3$ and $\chi_{\rm o}=-4/3$ on every background, and hence $\chi_{\rm d}-\chi_{\rm o}=4$.
	\item In the \textbf{second branch}, $\chi_{\rm d}=\chi_{\rm o}$ on every FLRW background, so that both numbers vanish, and so does the whole Hessian there. The extra modes are then invisible on FLRW, and their fate is decided by what happens next to it, i.e., by the first-order term of the Hessian in the anisotropy.
\end{itemize}

But what is the physical meaning of $\chi_{\rm d}-\chi_{\rm o}$? By \labelcref{eq:Kflrw}, it multiplies the squared accelerations of the anisotropies, and we now show that it is tied to a question left open in \cite{Moreno:2023arp}, namely under which conditions the tensor modes of a cosmological gravity have second-order equations. The link is that the anisotropies of Bianchi I can be seen as gravitational waves of infinite wavelength on FLRW \cite{Pontzen:2010eg,Pereira:2019mpp}. To see this, we take a tensor perturbation of FLRW, $g_{ij}=a^2(\delta_{ij}+h_{ij})$ with $h_{ij}$ transverse and traceless, and let its wave number go to zero, so that $h_{ij}$ only depends on time. Keeping only its diagonal components, as we do until \Cref{sec:comparison}, we obtain a Bianchi I metric with $a_i^2=a^2(1+h_i)$, where $h_i$ are the diagonal entries of $h_{ij}$. At linear order, its scale factors are
\begin{equation}
	a_i = a\left(1+\frac{h_i}{2}\right),
	\label{eq:tensorBI}
\end{equation}
and a comparison with \labelcref{eq:misner} gives $h_i=2\psi_i$, which explains the healthy sign of the kinetic terms of the anisotropies in \labelcref{eq:LGR}. Since $\sum_i\psi_i^2=6(\psi_+^2+\psi_-^2)$, the anisotropic block of \labelcref{eq:Kflrw} contributes to the Lagrangian the term
\begin{equation}
	L_{\rm BI} \supset 3a^3\left(\chi_{\rm d}-\chi_{\rm o}\right)\left(\ddot\psi_+^2+\ddot\psi_-^2\right) = \frac{1}{2}\,a^3\left(\chi_{\rm d}-\chi_{\rm o}\right)\sum_i\ddot\psi_i^2 .
	\label{eq:anisoblock}
\end{equation}
With $h_i=2\psi_i$, this becomes the term with four time derivatives of the quadratic action of the tensor modes at zero wave number,
\begin{equation}
	L^{(2)}_{\rm tensor} \supset \frac{a^3}{8}\left(\chi_{\rm d}-\chi_{\rm o}\right)\ddot h_{ij}\ddot h_{ij} .
	\label{eq:tensor}
\end{equation}
At zero wave number, rotational invariance leaves a single quadratic form in the traceless matrix $\ddot h_{ij}$, so that its diagonal components also fix the coefficient of the off-diagonal ones. The question of \cite{Moreno:2023arp}, however, concerns the tensor modes of any wave number, so let us therefore leave the homogeneous sector for a moment. For a density without derivatives of the curvature, this term comes from the second derivative of the density with respect to $R\indices{^{0i}_{0j}}$, which involves no spatial derivatives, and we therefore expect \labelcref{eq:tensor} to hold at any wave number. This is not a proof, though, since at nonzero wave number the perturbed Riemann tensor is no longer diagonal, and the density can no longer be written in terms of the edges alone. Nevertheless, we have checked \labelcref{eq:tensor} on two examples, by computing the tensor action that follows from our Lagrangian and comparing it with the published one. The first one is the theory studied in \cite{Yoshida:2017swb}, for which the coefficients of the terms $\ddot h^2$ and $\dot h^2$ of the tensor action can be read off from the homogeneous Lagrangian and agree with the published ones. The second one is the Weyl-squared density, whose value $\chi_{\rm d}-\chi_{\rm o}=4$ is in agreement with the fourth-order tensor equations found for it in \cite{Moreno:2023arp}. The condition $\chi_{\rm d}=\chi_{\rm o}$ is thus necessary for the tensor perturbations of FLRW to be of second order. In the homogeneous limit, this partly answers the question we started from.

Back in the homogeneous sector, both branches have actually been met before in individual theories. For the quartic, quintic and sextic densities of geometric inflation, the authors of \cite{BeltranJimenez:2020lee} reported that the higher-derivative terms survive on FLRW backgrounds with $\dot H\neq0$. Taking their result as it stands, since we have not computed $\chi_{\rm d}-\chi_{\rm o}$ for these densities, this would place them in the first branch away from de Sitter. The vanishing of the kinetic terms of the anisotropies on FLRW, characteristic of the second branch, was instead found for the cubic theory of geometric inflation by the same authors, who described it as strong coupling, and in \cite{Pookkillath:2020iqq}. It also occurs for functions of $R$ and $\cG$ \cite{DeFelice:2010hg}, which are not cosmological gravities, since they carry an extra scalar mode already on FLRW, but have $\chi_{\rm d}=\chi_{\rm o}$. This is because, by \labelcref{eq:invR,eq:quadGB}, $R$ and $\cG$ are linear in each time edge and depend on the three of them in the same way on FLRW, with $\partial R/\partial\lambda_{0i}=2$ and $\partial\cG/\partial\lambda_{0i}=8Y$. The number $\chi_{\rm d}-\chi_{\rm o}$ provides the criterion that separates these behaviors, and the remainder of this section deals with the second branch, which is the subtler one.

\subsection{The trace lemma}
\label{sec:tracelemma}

We are now left with the question of how the kinetic terms of the extra modes of the second branch look next to FLRW. One might expect the answer to depend on the density, but part of it is actually fixed by the symmetry of the problem before any density is chosen. The following lemma uses only the property that defines this branch, i.e., that the acceleration Hessian vanishes on every FLRW background, and its intuition can be seen in a much smaller problem, discussed right after it.
\begin{lemma}
	\label{lem:trace}
	For a cosmological gravity of the second branch whose Hessian is differentiable at FLRW, and in particular for any polynomial one, the trace of the acceleration Hessian and the sum of all its entries vanish at first order in the deviations of the edges from FLRW.
\end{lemma}
Imagine that all we know about a smooth function $f(x_1,x_2,x_3)$ is that it does not care about the order of its arguments and that it vanishes whenever they are equal. Close to the point where the three arguments coincide, the symmetry leaves room for a single first-order term, $c\,(\delta x_1+\delta x_2+\delta x_3)$. But $f$ stays zero along the line of equal arguments. Hence $c=0$, and $f$ can only start at second order, as the sum of the squared differences $(x_i-x_j)^2$ does. The trace of the Hessian behaves in the same way, except that it depends on six edges and that the symmetry allows two coefficients instead of one. We can see the same idea on the graph of \Cref{fig:cyclic-mean}, where the average of a deviation over the three cyclic relabelings of the axes is a deviation along FLRW.
\input{figures/cyclic-mean.tex}
\begin{proof}
	In \labelcref{eq:hessian}, the second derivative of $\cL$ vanishes on FLRW in the second branch, so that the variation of the prefactor only enters at second order. On FLRW, this prefactor is $a$ for $\cN=1$, and at first order $\cH_{ij}$ is thus $a$ times the first-order term of the second derivative, which depends on the edges alone. We call $\delta\lambda_{ab}$ the deviations of the six edges from a point of FLRW, so that
	\begin{equation}
		\lambda_{0i} = X+\delta\lambda_{0i}, \qquad \lambda_{ij} = Y+\delta\lambda_{ij} .
		\label{eq:deviations}
	\end{equation}
	The trace $\sum_i\cH_{ii}$ does not change when the three spatial labels are permuted, since a permutation $\sigma$ of these labels is a relabeling of the spatial axes, which leaves the density unchanged, and it only permutes the rows and the columns of the Hessian in the same way,
	\begin{equation}
		\sum_i\cH_{ii}\ \longrightarrow\ \sum_i\cH_{\sigma(i)\sigma(i)} = \sum_i\cH_{ii} ,
		\label{eq:tracepermutation}
	\end{equation}
	and its first-order term is a linear function of the six deviations with the same property. It must therefore take the form
	\begin{equation}
		\sum_i\cH_{ii} \mathrel\approx \tau_{\rm t}\sum_i\delta\lambda_{0i}+\tau_{\rm s}\sum_{i<j}\delta\lambda_{ij} ,
		\label{eq:trace}
	\end{equation}
	with one coefficient for the time edges, $\tau_{\rm t}$, and one for the space edges, $\tau_{\rm s}$. Here and below, $\approx$ means equal up to terms of higher order in the deviations, which is where the differentiability of the Hessian enters.\footnote{Something worth keeping in mind is that, for a polynomial density, these terms are of second order. For the nonpolynomial densities of \Cref{sec:nonpoly}, instead, we shall see that the Hessian is not differentiable at FLRW, so that the lemma does not apply to them.} To fix $\tau_{\rm t}$ and $\tau_{\rm s}$, we now choose the deviations along FLRW itself, which means moving to a nearby FLRW point, $\delta\lambda_{0i}=\delta X$ and $\delta\lambda_{ij}=\delta Y$. In this case, the left-hand side of \labelcref{eq:trace} vanishes, because in the second branch the Hessian vanishes on every FLRW background, and therefore
	\begin{equation}
		3\tau_{\rm t}\,\delta X+3\tau_{\rm s}\,\delta Y = 0
		\label{eq:tracealong}
	\end{equation}
	for any $\delta X$ and $\delta Y$, which forces $\tau_{\rm t}=\tau_{\rm s}=0$. The sum of all the entries is also invariant under these permutations, and the same argument gives
	\begin{equation}
		\sum_{i,j}\cH_{ij} \mathrel\approx \tau'_{\rm t}\sum_i\delta\lambda_{0i}+\tau'_{\rm s}\sum_{i<j}\delta\lambda_{ij} , \qquad \tau'_{\rm t}=\tau'_{\rm s}=0 .
		\label{eq:sumentries}
	\end{equation}
\end{proof}

\Cref{lem:trace}, which we shall call the \textbf{trace lemma}, is the structural result of this work, in the sense that it fixes the sign structure of the kinetic terms of the second branch without any reference to the details of the density. To see what it implies for the kinetic matrix, we go back to the Misner variables, for which \labelcref{eq:misner} gives
\begin{equation}
	\sum_\pm\frac{\partial\psi_i}{\partial\psi_\pm}\,\frac{\partial\psi_j}{\partial\psi_\pm} = 6\,\delta_{ij}-2 .
	\label{eq:misnersum}
\end{equation}
By \labelcref{eq:Kchain,eq:dlambda}, the entry of $\cK$ along the volume is, as on FLRW, $e^{3\alpha}$ times the sum of all the entries of the second derivative of $\cL$, while summing \labelcref{eq:Kchain} over the two anisotropies with the help of \labelcref{eq:misnersum} gives the trace of the anisotropic block,
\begin{equation}
	\sum_\pm\cK_{\pm\pm} = e^{3\alpha}\sum_{i,j}\left(6\,\delta_{ij}-2\right)\frac{\partial^2\cL}{\partial\lambda_{0i}\,\partial\lambda_{0j}} = e^{3\alpha}\bigg(6\sum_i\frac{\partial^2\cL}{\partial\lambda_{0i}^2}-2\sum_{i,j}\frac{\partial^2\cL}{\partial\lambda_{0i}\,\partial\lambda_{0j}}\bigg) .
	\label{eq:anisotrace}
\end{equation}
By the trace lemma, both the volume entry and this trace vanish at first order. Close to FLRW, the kinetic matrix of the anisotropies is therefore traceless, so that it has eigenvalues of both signs unless it vanishes identically at first order. The lemma does not guarantee, however, that the first-order term is different from zero. If it vanishes, the question of the signs moves to the next order. Whether it is different from zero has to be checked theory by theory, and we do so for the cubic family in the next subsection.

The presence of a ghost, instead, does not depend on the trace lemma, since any non-degenerate dependence of the Lagrangian on the accelerations brings one \cite{Woodard:2015zca}. As we shall see in \Cref{sec:instability} for the cubic family, the vanishing of the trace and of the volume entry has another consequence, namely that some extra modes grow instead of oscillating.

\subsection{The cubic family of the second branch}
\label{sec:cubicfamily}

We now look for the theories that belong to the second branch, starting from the lowest order. At quadratic order, the answer is somewhat disappointing. The cosmological gravities of this order are, as we saw in \Cref{sec:tensor}, the combinations of the Gauss-Bonnet and Weyl-squared densities, of which the latter belongs to the first branch, while the former has $\chi_{\rm d}=\chi_{\rm o}=0$ by \labelcref{eq:quadstepC,eq:quadraticA}. The only quadratic density of the second branch is therefore the Gauss-Bonnet one, which has no dynamics at all. The cubic order is the lowest one at which the second branch is not trivial, and it is also the order of the theory whose instability \cite{Pookkillath:2020iqq,BeltranJimenez:2020lee} motivated this work.

For the cubic density \labelcref{eq:L3}, the difference $\chi_{\rm d}-\chi_{\rm o}$ is linear in $X$ and $Y$, since the second derivatives of a cubic density are linear in the edges. Asking it to vanish on every FLRW background thus gives two more conditions on the couplings, one for each of $X$ and $Y$. Together with $f_3=f_2=0$, needed for $\cL|_{\rm FLRW}$ to be affine in $X$, they fix $c_1,\ldots,c_4$ in terms of $c_5,\ldots,c_8$. The four-parameter family that remains contains the trivial densities $\cV_1$ and $\cV_2$ of \labelcref{eq:cubicTrivial}, which vanish identically in four dimensions, as we saw in \Cref{sec:secondorder}, and on Bianchi I it therefore depends on two combinations of the couplings only. We refer to \Cref{app:cubic} for the intermediate steps of this subsection, which lead, in terms of the cubic graphs of \Cref{fig:graph}, to
\begin{equation}
	\cL_3\big|_{\rm BI} = c_A\,\cA+c_B\,\cB,
	\label{eq:twocouplings}
\end{equation}
where the two couplings are the following combinations of those of \labelcref{eq:L3},
\begin{subequations}
	\label{eq:cAcB}
	\begin{align}
		c_A &= c_5+2c_6+6c_7, \label{eq:cA}\\
		c_B &= 7c_5+14c_6+48c_7+3c_8 . \label{eq:cB}
	\end{align}
\end{subequations}
The first density contains only the triangles and the paths of \Cref{fig:graph},
\begin{equation}
	\cA = -8\sum_{a<b<c}\lambda_{ab}\lambda_{bc}\lambda_{ac}+4\sum_{a<d}\,\sum_{b\neq c}\lambda_{ab}\lambda_{bc}\lambda_{cd}.
	\label{eq:ABa}
\end{equation}
The first sum runs over the four triangles. In the second one, $b$ and $c$ are the two labels different from $a$ and $d$, taken in both orders, so that each of the twelve paths appears once. The second density is cubic in the Weyl tensor $C\indices{^{\mu\nu}_{\rho\sigma}}$,
\begin{equation}
	\cB = \frac{C_3}{6}, \qquad C_3 \equiv C\indices{_{\mu\nu}^{\rho\sigma}}C\indices{_{\rho\sigma}^{\xi\tau}}C\indices{_{\xi\tau}^{\mu\nu}} ,
	\label{eq:ABb}
\end{equation}
and we show in \Cref{app:cubic} that on Bianchi I it reduces to
\begin{equation}
	\cB = y_1y_2y_3, \qquad y_i \equiv \lambda_{0i}+\lambda_{jk}-\frac{R}{6} .
	\label{eq:Byi}
\end{equation}
In words, $y_i$ is the sum of the two edges of the $i$-th perfect matching minus the mean of the three such sums, $R/6$, and hence $\sum_iy_i=0$.

On FLRW, the three perfect matchings take the same value $X+Y$, the $y_i$ vanish, and so does $\cB$, as expected for a conformally flat metric. The density $\cA$, on the other hand, carries the whole FLRW density \labelcref{eq:FLRWb}, as one finds by inserting \labelcref{eq:graphsFLRW} into \labelcref{eq:ABa},
\begin{equation}
	\cA\big|_{\rm FLRW} = -8\left(3X^2Y+Y^3\right)+4\left(6X^2Y+6XY^2\right) = 8Y^2\left(3X-Y\right).
	\label{eq:ApropA}
\end{equation}
No triangle or path contains three time edges, so that $\cA$ has no term $X^3$, and the terms $X^2Y$ cancel between the triangles and the paths, which is all that $\cA$ needs to be a cosmological gravity. The FLRW cosmology of the family thus depends on $c_A$ only, while $c_B$ is invisible on FLRW and shows up only once the background is anisotropic.

We can now go back to the question left open by the trace lemma, namely whether the first-order term of the Hessian is different from zero. To this end, we need the second derivatives of the family with respect to the time edges, which will also be the main input of the rest of the paper. They follow from inserting the coefficients \labelcref{eq:sAB} into the second derivatives \labelcref{eq:cubicHess} of a general cubic density, and with $\sum_iy_i=0$ one finds, for $i\neq j$,
\begin{subequations}
	\label{eq:Aprop}
	\begin{align}
		\frac{\partial^2\cL_3}{\partial\lambda_{0i}^2} &= \frac{2}{3}\,c_B\,y_i, \label{eq:HessDiag}\\
		\frac{\partial^2\cL_3}{\partial\lambda_{0i}\,\partial\lambda_{0j}} &= \frac{2}{3}\,c_B\,y_k-4c_A\left(2\lambda_{ij}-\lambda_{ik}-\lambda_{jk}\right). \label{eq:ApropB}
	\end{align}
\end{subequations}
Both expressions vanish on FLRW, as they must in the second branch. Since they are linear in the edges, they also give the Hessian next to FLRW, at first order in the anisotropy. In agreement with the trace lemma, its trace and the sum of its entries vanish, because $\sum_iy_i=0$ and the brackets of \labelcref{eq:ApropB} add up to zero over the three pairs. The matrix itself vanishes identically only for $c_A=c_B=0$, since \labelcref{eq:HessDiag} requires $c_B=0$ and \labelcref{eq:ApropB} then forces $c_A=0$. In that case the density is zero on Bianchi I, so that for every other member of the family the first-order term left open by the trace lemma is different from zero.

Within this family, the cubic theory of geometric inflation, whose instability on Bianchi I was found in \cite{Pookkillath:2020iqq,BeltranJimenez:2020lee}, has the couplings $c_5=4$, $c_6=-8$, $c_7=1$ and $c_8=12$ in the basis \labelcref{eq:basis}, as one reads from (1), (2) and (4) of \cite{Arciniega:2018fxj}. By \labelcref{eq:cAcB}, it is thus the point
\begin{equation}
	c_A = -6, \qquad c_B = 0 .
	\label{eq:PDSpoint}
\end{equation}
Our results for the family can thus be compared with these works at this point, and they extend them to the whole plane of couplings. In this sense, the theory of geometric inflation is not isolated, since, by \labelcref{eq:ApropA}, all the theories with $c_A=-6$ share its cosmology on FLRW, while they differ through $c_B$ in the anisotropic sector.

\section{The instability of the cubic family}
\label{sec:instability}

In the second branch, the trace lemma tells us that the kinetic matrix of the extra modes has no definite sign next to FLRW, unless it vanishes at first order, but it does not tell how fast the extra modes evolve. To answer this question, we need the full dynamics of a concrete family of theories. The natural choice is the cubic family \labelcref{eq:twocouplings}, the lowest order at which the second branch is not trivial, as we saw in \Cref{sec:cubicfamily}. It contains the theory studied in \cite{Pookkillath:2020iqq,BeltranJimenez:2020lee} and depends on Bianchi I on two couplings only. We shall proceed step by step. Before anything else, we need the equations of the family and a background to perturb, and a de Sitter universe with a small shear will do. On this background, we then compute the kinetic matrix and the rates of the extra modes, and we close by comparing them with the results of \cite{Pookkillath:2020iqq,BeltranJimenez:2020lee} and by discussing their meaning and their regime of validity.

\subsection{Equations and the de Sitter background}
\label{sec:background}

We add the cubic family of the second branch to GR with a cosmological constant $\Lambda$, which will provide the de Sitter background announced above,
\begin{equation}
	S = \int d^4x\sqrt{-g}\left[\frac{\Mp^2}{2}\left(R-2\Lambda\right)+\frac{\beta}{\Mp^2}\,\cL_3\right].
	\label{eq:action}
\end{equation}
$\Mp$ is the reduced Planck mass and $\cL_3$ is given on Bianchi I by \labelcref{eq:twocouplings}. The dimensionless coupling $\beta$ measures the overall strength of the cubic term, while the couplings $c_A$ and $c_B$ fix its shape. This splitting is redundant, since $\beta$ could be absorbed into $c_A$ and $c_B$, but it follows the normalization of \cite{Pookkillath:2020iqq}, so that the comparison of \Cref{sec:comparison} is direct, and it separates the strength of the correction, on which its regime of validity depends, from its shape. We keep $\Mp$ explicit for the same reason.

To obtain the equations, we use the minisuperspace Lagrangian \labelcref{eq:LBI} in the Misner variables \labelcref{eq:misner}. As we saw in \Cref{sec:tensor}, the edges depend only on the derivatives of $\alpha$ and $\psi_\pm$, and $\sqrt{-g}=\cN e^{3\alpha}$. The Lagrangian $L_{\rm BI}$ therefore depends on $\alpha$ only through an overall factor $e^{3\alpha}$, and it does not depend on $\psi_\pm$ themselves. Its Euler-Lagrange equations are of the form \labelcref{eq:EL}, and for $\psi_\pm$ their first term vanishes. Hence, the equations of the anisotropies express the conservation of two momenta, in the same way as the momentum of a free particle is conserved because its Lagrangian does not depend on its position. Explicitly, these equations read
\begin{equation}
	\Pi_\pm \equiv \frac{\partial L_{\rm BI}}{\partial\dot\psi_\pm}-\frac{d}{dt}\frac{\partial L_{\rm BI}}{\partial\ddot\psi_\pm}, \qquad \dot\Pi_\pm = 0 ,
	\label{eq:equationsA}
\end{equation}
where the quantities $\Pi_\pm$ are the momenta conjugate to $\psi_\pm$ in the Hamiltonian formulation of higher-derivative theories due to Ostrogradsky \cite{Woodard:2015zca}.

The equation of the lapse, whose Lagrangian contains $\dot\cN$ through the time edges but not $\ddot\cN$, is the Hamiltonian constraint,
\begin{equation}
	\cC \equiv \left[\frac{\partial L_{\rm BI}}{\partial\cN}-\frac{d}{dt}\frac{\partial L_{\rm BI}}{\partial\dot{\cN}}\right]_{\cN=1} = 0 ,
	\label{eq:equationsB}
\end{equation}
and we set $\cN=1$ only after the variation, as discussed in \Cref{sec:hessian}. The constraint is preserved by the evolution, so that we can use it in place of the equation of $\alpha$, as we show in \Cref{app:rates}. Once \labelcref{eq:equationsA} is integrated, we are thus left with the two equations $\Pi_\pm={\rm const}$ and the constraint \labelcref{eq:equationsB}, all of second order in the three variables $(H,\dot\psi_+,\dot\psi_-)$. In GR, $H$ is fixed algebraically by the constraint and $\dot\psi_\pm$ by the conserved momenta, so that here all three can carry extra modes.

On FLRW, the constraint reduces to the first Friedmann equation. Since $\cB$ vanishes on FLRW, only $\cA$ contributes there, through \labelcref{eq:ApropA}. With $R=6(X+Y)$ by \labelcref{eq:invR}, the minisuperspace Lagrangian is the first expression below, where $X$ and $Y$ now contain the lapse as in \labelcref{eq:eigen}. Varying it with respect to $\cN$ and setting $\cN=1$ gives the second one,
\begin{subequations}
	\label{eq:friedmannAll}
	\begin{gather}
		L_{\rm BI}\big|_{\rm FLRW} = \cN a^3\left[\frac{\Mp^2}{2}\left(6X+6Y-2\Lambda\right)+\frac{8\,\beta\,c_A}{\Mp^2}\,Y^2\left(3X-Y\right)\right], \label{eq:LFLRW}\\
		3H^2-\frac{8\,\beta\,c_A}{\Mp^4}H^6 = \Lambda, \label{eq:friedmann}
	\end{gather}
\end{subequations}
which is algebraic in $H$, as expected for a cosmological gravity. Its solutions with constant $H=H_0$ are de Sitter spacetimes, which will be our background. On them, the term of the Lagrangian quadratic in the shear, i.e., the kinetic term of the anisotropies, is that of GR multiplied by $\cT/\Mp^4$, with
\begin{equation}
	\cT \equiv \Mp^4-8\,\beta\,c_AH_0^4 ,
	\label{eq:friedmannB}
\end{equation}
as we show in \Cref{app:rates}. We assume $\cT\neq0$ from now on. For $\cT=0$, the anisotropies have no kinetic term at this order, and $H_0^2$ is a multiple root of \labelcref{eq:friedmann}, since the derivative of its left-hand side with respect to $H^2$ at $H_0$ is $3\cT/\Mp^4$.

At first order in the anisotropy, the equations around de Sitter are thus those of GR up to the factor $\cT/\Mp^4$, so that, by the conservation of $\Pi_\pm$, the shear decays as in GR \cite{Wald:1983ky}, and our background is
\begin{equation}
	\alpha = H_0t+O(\epsilon^2), \qquad \left(\dot\psi_+,\dot\psi_-\right) = \epsilon\,H_0\left(\cos\vartheta,\sin\vartheta\right)e^{-3H_0t},
	\label{eq:background}
\end{equation}
where $\epsilon$ is the size of the shear in units of $H_0$ at $t=0$ and $\vartheta$ is its direction in the plane of the anisotropies. Since the origin of time is arbitrary, we evaluate the rates of the next subsection at $t=0$, so that $\epsilon$ stands for the size of the shear at the moment considered. The cubic terms modify this background from second order in $\epsilon$ on, and we need that order just for the comparison of \Cref{sec:comparison}.

\subsection{Kinetic matrix and rates}
\label{sec:rates}

We can now turn to the perturbations of \labelcref{eq:background}. Their highest derivatives are controlled by the kinetic matrix $\cK$ of \labelcref{eq:Kchain}. It deserves this name, since the variables $(H,\dot\psi_+,\dot\psi_-)$ obey second-order equations and $\cK$ multiplies their second derivatives, as in the analysis of degenerate higher-order theories \cite{Langlois:2015cwa}. Since $\cK$ vanishes on FLRW in the second branch, by \labelcref{eq:Kflrw}, we need it at first order in $\epsilon$. To this order, the Hubble rates \labelcref{eq:hubble} of the background \labelcref{eq:background} satisfy the relations
\begin{equation}
	H_i = H_0+\dot\psi_i, \qquad \ddot\psi_i = -3H_0\dot\psi_i, \qquad \sum_i\dot\psi_i = 0,
	\label{eq:bgrelations}
\end{equation}
with $\dot\psi_i$ related to $\dot\psi_\pm$ by \labelcref{eq:misner}. With them, \labelcref{eq:eigen} gives the edges together with the combinations that enter \labelcref{eq:Aprop},
\begin{subequations}
	\label{eq:firstorder}
	\begin{align}
		\lambda_{0i} = \lambda_{jk} &= H_0^2-H_0\dot\psi_i , \label{eq:edges1} \\
		y_i &= -2H_0\dot\psi_i , \label{eq:yi1} \\
		2\lambda_{ij}-\lambda_{ik}-\lambda_{jk} &= -3H_0\dot\psi_k . \label{eq:comb1}
	\end{align}
\end{subequations}
Inserting these values into \labelcref{eq:Aprop} gives, for $i\neq j$,
\begin{subequations}
	\label{eq:kineticHess}
	\begin{align}
		\frac{\partial^2\cL_3}{\partial\lambda_{0i}^2} &= -\frac{4}{3}\,c_B\,H_0\dot\psi_i, \label{eq:edgeHess1A}\\
		\frac{\partial^2\cL_3}{\partial\lambda_{0i}\,\partial\lambda_{0j}} &= \frac{4}{3}\left(9c_A-c_B\right)H_0\dot\psi_k . \label{eq:edgeHess1B}
	\end{align}
\end{subequations}
With the factor $\beta/\Mp^2$ of \labelcref{eq:action} and $e^{3\alpha}=1$ at $t=0$, \labelcref{eq:Kchain} then gives the kinetic matrix,
\begin{equation}
	\cK = -\frac{24\,\beta\,H_0^2\,\epsilon}{\Mp^2}\begin{pmatrix} 0 & 3c_A\cos\vartheta & 3c_A\sin\vartheta \\ 3c_A\cos\vartheta & \kappa\cos\vartheta & -\kappa\sin\vartheta \\ 3c_A\sin\vartheta & -\kappa\sin\vartheta & -\kappa\cos\vartheta \end{pmatrix}, \qquad \kappa \equiv 6c_A-c_B .
	\label{eq:kinetic}
\end{equation}
The volume entry of $\cK$ vanishes and its anisotropic block is traceless, as required by \Cref{lem:trace}. Thus, $\cK$ has eigenvalues of both signs for every theory of the family and every direction of the shear. Its determinant is proportional to $\epsilon^3c_A^2\,\kappa\cos(3\vartheta)$, so that it degenerates for $c_A=0$, for $\kappa=0$ and in the six directions in which $\cos(3\vartheta)=0$, i.e., $\vartheta=(2n+1)\pi/6$ with $n=0,\dots,5$, in which one of the three $\dot\psi_i$ vanishes. Away from these cases, $\cK$ has rank three, and the three variables are genuine extra modes.

The rates of the extra modes follow from this matrix, but how large should we expect them to be? Let us go back to the oscillator of Pais and Uhlenbeck of \cref{fn:PU}. Its extra mode has $\omega^2=-1/\mu$, so that the smaller the coefficient of $\ddot q^2$, the faster this mode oscillates, or grows when $\mu>0$. The reader may picture a mass attached to a spring, which oscillates faster and faster as the mass is reduced while the spring is kept the same. In our case, $\cK$ plays the role of $\mu$. Since it is of order $\epsilon$, the relation $\omega^2=-1/\mu$ leads us to expect rates of order $1/\sqrt{\epsilon}$, much larger than $H_0$ for a small shear. This is also what the mass terms found in \cite{Pookkillath:2020iqq} for the cubic theory of geometric inflation suggest, since they grow as the inverse of the anisotropy. In other words, the smaller the anisotropy, the larger the rates, which is not quite the reward one would expect for keeping the Friedmann equations of second order.

To obtain them, we perturb the background \labelcref{eq:background} with a time dependence $e^{\gamma t}$ and freeze the coefficients. This is justified when the rates are much larger than $H_0$, the rate at which the coefficients change, which we can only check a posteriori and do in \Cref{sec:interpretation}. At leading order in $\epsilon$, only $\cK$ and the mass terms of order $\epsilon^0$ survive, and the latter are $\cT/\Mp^4$ times those of GR, as we show in \Cref{app:rates}. For $c_A\neq0$, each fast diagonal mode then has a squared rate
\begin{equation}
	\gamma^2 = \frac{\cT}{4\,\beta\,c_AH_0^2\,\epsilon\,\nu},
	\label{eq:ratesA}
\end{equation}
where $\nu$ is one of the non-zero roots of the cubic equation
\begin{equation}
	\nu^3-\left(r^2-9\right)\nu-9\,r\cos(3\vartheta) = 0, \qquad r \equiv \frac{\kappa}{c_A} .
	\label{eq:ratesB}
\end{equation}
Together, \labelcref{eq:ratesA,eq:ratesB} give in closed form the rates of the diagonal homogeneous modes of the cubic family, for any direction of the shear, and they are the main quantitative result of this work. The two equations play different roles. The overall size of the rates is set by \labelcref{eq:ratesA}, whereas only the ratio $r$ of the couplings and the direction of the shear enter \labelcref{eq:ratesB}.

\begin{figure}[t]
	\centering
	\includegraphics[width=0.98\textwidth]{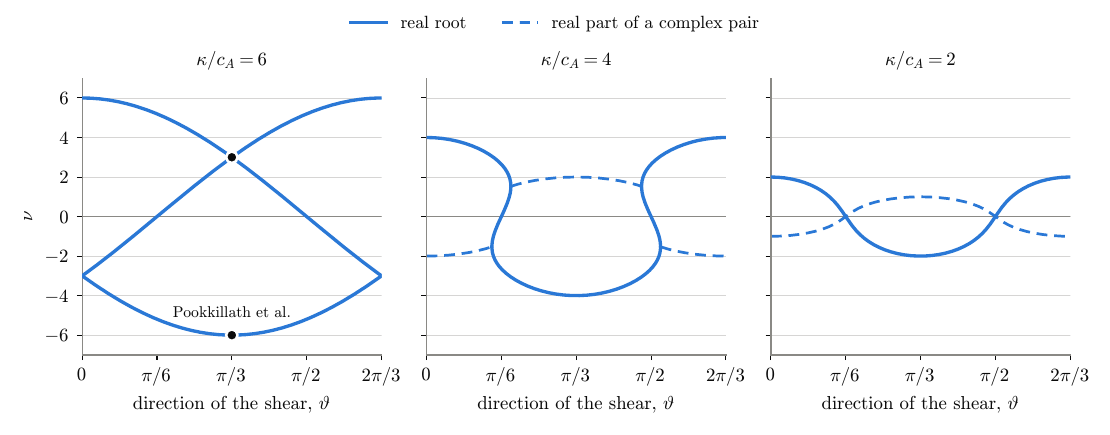}
	\caption{Roots $\nu$ of the cubic \labelcref{eq:ratesB} as functions of the direction $\vartheta$ of the background shear, for three values of $r=\kappa/c_A$. One period, $2\pi/3$, is shown. Solid lines are real roots and the dashed line is the real part of a complex pair. The dots mark the theory and the background of \cite{Pookkillath:2020iqq}, $r=6$ and $\cos(3\vartheta)=-1$, where $\nu=(-6,3,3)$.}
	\label{fig:roots}
\end{figure}

Let us first see which modes grow. The cubic \labelcref{eq:ratesB} has no quadratic term because the volume entry and the trace of the anisotropic block of \labelcref{eq:kinetic} vanish, so that its three roots add up to zero. Unless they all vanish, they are either real with both signs, or one real root and a complex pair. In both cases, and whatever the signs of $\beta$ and $\cT$, at least one of the values of $\gamma^2$ is positive or complex, so that one mode grows. The first case occurs when the discriminant $-4p^3-27q^2$ of a cubic $\nu^3+p\,\nu+q$ is not negative. For our cubic, $p=9-r^2$ and $q=-9r\cos(3\vartheta)$, and this condition reads
\begin{equation}
	4\left(r^2-9\right)^3 \geq 2187\,r^2\cos^2(3\vartheta),
	\label{eq:discriminant}
\end{equation}
and the roots are shown in \Cref{fig:roots} for three values of $r$.

This conclusion has exceptions, which correspond to the cases in which $\cK$ degenerates. A root $\nu=0$ corresponds to a null direction of $\cK$, along which the rate is not fixed at this order. It appears when $\kappa\cos(3\vartheta)=0$, i.e., in the degenerate cases with $c_A\neq0$, and the other two roots are then
\begin{equation}
	\nu = \pm\sqrt{r^2-9} .
	\label{eq:nuzero}
\end{equation}
They are real with opposite signs for $r^2>9$ and imaginary for $r^2<9$, so that a growing mode is still present. This fails only for $r^2=9$, i.e., $c_B=3c_A$ or $c_B=9c_A$, in the six directions with $\cos(3\vartheta)=0$. There, the three roots vanish, and the leading order in $\epsilon$ does not determine the rates. The last exception is $c_A=0$, which \labelcref{eq:ratesA,eq:ratesB} exclude. Then, the density vanishes on FLRW, as $\cB$ does by \labelcref{eq:Byi}, $\cT=\Mp^4$ by \labelcref{eq:friedmannB}, and the row and the column of the volume in \labelcref{eq:kinetic} vanish, so that $H$ is not an extra mode at this order. The two anisotropic modes then follow directly from the determinant of \Cref{app:rates}, and one of them grows, since their squared rates are
\begin{equation}
	\gamma^2 = \pm\frac{\Mp^4}{4\,\beta\,\kappa\,H_0^2\,\epsilon} .
	\label{eq:cAzero}
\end{equation}

With this settled, two statements must be kept apart.
\begin{itemize}
	\item The first one is that some of the modes are ghosts. Where $\cK$ is non-degenerate, this follows from the higher-derivative character of the equations alone, as for the oscillator of \cref{fn:PU}, and it does not depend on the signs of the entries of $\cK$.
	\item The second one is that some of these modes grow exponentially instead of oscillating. As we saw after \labelcref{eq:ratesB}, this follows from the vanishing of the volume entry and of the trace of the anisotropic block, since the roots of the cubic then add up to zero and the three values of $\gamma^2$ cannot have a common sign outside the degenerate case just described. Which modes grow depends on the sign of $\cT/(\beta\,c_A)$ and on the direction of the shear.
\end{itemize}

It remains to see how large the rates are, which is fixed by \labelcref{eq:ratesA}. When the curvature terms dominate in \labelcref{eq:friedmannB}, $\cT\to-8\,\beta\,c_AH_0^4$ and
\begin{equation}
	\gamma^2 = -\frac{2H_0^2}{\epsilon\,\nu} ,
	\label{eq:curvdom}
\end{equation}
so that the rate is of order $H_0/\sqrt{\epsilon}$. When GR dominates instead, $\cT\to\Mp^4$, and the rate is larger than this by a factor of order $(\Mp^4/|\beta|H_0^4)^{1/2}$, which is large in that regime. In both cases, the rate is proportional to $1/\sqrt{\epsilon}$, as the oscillator led us to expect. This has a rather counterintuitive consequence. Since the shear decays as $e^{-3H_0t}$ by \labelcref{eq:background}, the value of $\epsilon$ at later times is smaller, and the rate therefore grows as the Universe isotropizes, i.e., the closer the background gets to FLRW, the faster the instability. What this behavior means is the subject of \Cref{sec:interpretation}.

\subsection{Comparison with the cubic theory of geometric inflation}
\label{sec:comparison}

Let us now compare our results with the cubic theory of geometric inflation. As we saw at the end of \Cref{sec:cubicfamily}, the theory studied in \cite{Pookkillath:2020iqq,BeltranJimenez:2020lee} is the point \labelcref{eq:PDSpoint} of the cubic family, i.e., $r=6$ by \labelcref{eq:ratesB}. By the normalization chosen after \labelcref{eq:action}, our coupling $\beta$ is that of the first of these works, while a comparison of the two actions shows that it is $-1/8$ of that of the second. We start with the background, for which we need the second order in $\epsilon$ announced in \Cref{sec:background}. In \cite{Pookkillath:2020iqq}, it has scale factors $a_1=a$ and $a_2=a_3=b$ in their notation, i.e., $\psi_-=0$ in \labelcref{eq:misner}. The amplitude of the anisotropy is a free constant, which they call $C_1$ and we call $\zeta$, since $C$ denotes the Weyl tensor. At second order in $\zeta$, the solution of \labelcref{eq:equationsA,eq:equationsB} with this symmetry reads
\begin{equation}
	\psi_+ = \zeta e^{-3H_0t}+B_2\,\zeta^2\,e^{-6H_0t}, \qquad \alpha = H_0t+A_2\,\zeta^2\,e^{-6H_0t},
	\label{eq:secondorderA}
\end{equation}
where the coefficients $A_2$ and $B_2$ follow from \labelcref{eq:equationsA,eq:equationsB} at order $\zeta^2$,
\begin{equation}
	A_2 = -\frac{3\left(\Mp^4+104\,\beta\,c_AH_0^4\right)}{4\,\cT}, \qquad B_2 = \frac{24\,\beta\left(7c_A-c_B\right)H_0^4}{\cT} .
	\label{eq:secondorderB}
\end{equation}
At the point \labelcref{eq:PDSpoint}, \labelcref{eq:secondorderA,eq:secondorderB} reproduce the second-order solution of \cite{Pookkillath:2020iqq}, and the constraint and the equations of the scale factors coincide term by term with their fourth-order equations. The same holds for three different scale factors and the corresponding solution of \cite{BeltranJimenez:2020lee}. There, the determinant of the principal part of the equations factorizes into three quadratic polynomials of the shear, which we can now identify. Since the diagonal entries of the Hessian of $\cA$ vanish by \labelcref{eq:HessDiag}, its determinant is twice the product of its off-diagonal entries, i.e., of the terms proportional to $c_A$ in \labelcref{eq:ApropB}, and these are the three factors. Their limit of small anisotropy is \labelcref{eq:edgeHess1B}.

With the background in agreement, we now turn to the rates. For $r=6$, the condition \labelcref{eq:discriminant} reads $\cos^2(3\vartheta)\leq1$, so that the three roots of \labelcref{eq:ratesB} are real for every direction. The bound \labelcref{eq:discriminant} is saturated exactly where $\cos^2(3\vartheta)=1$, i.e., by \labelcref{eq:misner,eq:background}, in the directions with two equal scale factors, in which the cubic has a double root. Since \labelcref{eq:secondorderA} gives $\dot\psi_+=-3H_0\zeta e^{-3H_0t}$ and $\dot\psi_-=0$ at first order, a comparison with \labelcref{eq:background} yields, for the background of \cite{Pookkillath:2020iqq},
\begin{equation}
	\epsilon = 3\zeta e^{-3H_0t}, \qquad \vartheta = \pi \quad (\zeta>0) ,
	\label{eq:PDSbackground}
\end{equation}
where $t$ is the time at which the rates are evaluated. It plays the role of $t=0$ in \labelcref{eq:background}, since a shift of time only rescales $\epsilon$ there. On this background, the cubic \labelcref{eq:ratesB} becomes $(\nu+6)(\nu-3)^2=0$, and \labelcref{eq:ratesA} gives
\begin{subequations}
	\label{eq:PDS}
	\begin{align}
		\gamma^2 &= \frac{\left(\Mp^4+48\,\beta\,H_0^4\right)e^{3H_0t}}{432\,\beta\,H_0^2\,\zeta} \qquad (\nu=-6), \label{eq:PDSa}\\
		\gamma^2 &= -\frac{\left(\Mp^4+48\,\beta\,H_0^4\right)e^{3H_0t}}{216\,\beta\,H_0^2\,\zeta} \qquad (\nu=3,\ \text{twice}) . \label{eq:PDSb}
	\end{align}
\end{subequations}
The double root, however, hides a small subtlety. For $\nu=3$, the frozen equations of \Cref{app:rates} have only one solution of the form $v\,e^{\gamma t}$ instead of two, with $v$ proportional to $(1,-1,0)$ in the variables $(\alpha,\psi_+,\psi_-)$. In the language of linear algebra, the double eigenvalue has a single eigenvector. The second solution with the same rate then grows as $t\,e^{\gamma t}$, as for a critically damped oscillator, whose characteristic equation also has a double root. The rates \labelcref{eq:PDS} are not affected, and the terms of higher order in $\epsilon$ that we have neglected \mbox{may split the double root.}

We need one last step to compare these rates with those of \cite{Pookkillath:2020iqq}, since the modes studied there are of odd parity with respect to the rotations around the axis. As their metric perturbation (14) shows, these modes live in the components that mix the axis with the transverse plane and in the off-diagonal components within that plane. Their homogeneous counterparts are thus off-diagonal components of the spatial metric, which the diagonal ansatz \labelcref{eq:BI} does not contain. We therefore leave it and consider a general homogeneous spatial metric, with one off-diagonal component switched on at a time. This is consistent at linear order, since the reflections of the axes forbid any mixing of such a component with the other two or with the diagonal ones. The Lagrangian depends only on the time derivatives of this component, since a constant value of it amounts to a linear change of the spatial coordinates. Each off-diagonal component therefore carries one extra mode, whose rate is given, as we show in \Cref{app:rates}, by \labelcref{eq:ratesA} with
\begin{equation}
	\nu_{(ij)} = -\frac{r}{2}\,\frac{\dot\psi_k}{\epsilon\,H_0} .
	\label{eq:offdiag}
\end{equation}
On the background \labelcref{eq:PDSbackground}, whose axis is the first direction, $\dot\psi_k/(\epsilon H_0)=(2,-1,-1)$ by \labelcref{eq:misner}. The two components that mix the axis with a transverse direction therefore have $\nu=3$, and the component with two transverse directions has $\nu=-6$. These are the same values as in \labelcref{eq:PDSa,eq:PDSb}. Is this agreement a consequence of the symmetry around the axis? Only in part. The rotations around the axis turn $\psi_-$, the anisotropy that breaks the equality of the two scale factors, into the transverse off-diagonal component, and both have $\nu=-r$ on this background for any $r$, since the cubic \labelcref{eq:ratesB} factorizes for $\cos(3\vartheta)=-1$ as
\begin{equation}
	\left(\nu+r\right)\left(\nu^2-r\,\nu+9\right) = 0 .
	\label{eq:factorized}
\end{equation}
The other two sectors, however, are not related by the symmetry; the rotations leave the volume and $\psi_+$ unchanged and turn into each other the two mixed components. The latter have $\nu=r/2$ by \labelcref{eq:offdiag}, whereas the volume and $\psi_+$ have the roots of the quadratic factor of \labelcref{eq:factorized}, and these coincide only for $r=\pm6$, where this factor becomes $(\nu\mp3)^2$. For any other value of $r$, the two sectors have different rates.

With the off-diagonal modes included, we can now compare our rates with theirs. In \cite{Pookkillath:2020iqq}, the odd modes are described by three fields $Z_1$, $Z_2$ and $Z_3$ with their Lagrangian (61), and the diagonal entries $\mu_{11}$ and $\mu_{33}$ of its mass matrix are given in the isotropic limit in their (68) and (70), where their $a_0^3$ is our $e^{3H_0t}$. In this Lagrangian, the kinetic term of $Z_1$, which their analysis identifies as the ghost, has the opposite sign to that of $Z_3$, so that $\gamma^2=\mu_{11}$ for the former and $\gamma^2=-\mu_{33}$ for the latter. The leading term of $\mu_{11}$ is then \labelcref{eq:PDSb}, and that of $-\mu_{33}$, for vanishing wave number along the axis, is \labelcref{eq:PDSa}. The leading terms of $\gamma^2$, signs included, thus agree with those of their study, although we compare rates only, since their canonical fields are normalized by kinetic coefficients that vanish at zero wave number. For $\cT>0$ and $\beta\,\zeta>0$, i.e., their case with a single ghost, the mode with $\nu=-6$ grows, as their tachyonic mode $Z_3$, which is not a ghost there. The modes with $\nu=3$, in turn, oscillate with a frequency that diverges in the isotropic limit, as $Z_1$. For $\beta\,\zeta<0$, the signs of $\gamma^2$ are exchanged and it is $Z_1$ that grows, \mbox{again as found there.}

We introduced the off-diagonal components to compare our rates with those of \cite{Pookkillath:2020iqq}, but they also allow us to come back to the exception left open after \labelcref{eq:nuzero} and to see whether a growing mode is present there as well. For the component in the plane of the directions $i$ and $j$, with $k$ the third one, the squared rate is
\begin{equation}
	\gamma^2 = -\frac{\cT}{2\,\beta\,\kappa\,H_0\,\dot\psi_k} ,
	\label{eq:offdiaggamma}
\end{equation}
as we show in \Cref{app:rates}, for $\dot\psi_k\neq0$ and also for $c_A=0$. For any direction of the shear, the three $\dot\psi_i$ add up to zero by \labelcref{eq:bgrelations} and cannot all vanish, so that for $\kappa\neq0$ two of them have opposite signs, and \labelcref{eq:offdiaggamma} is positive for one of the corresponding components. For $\kappa=0$, in turn, the roots of \labelcref{eq:ratesB} are $0$ and $\pm3i$, and one of the diagonal modes grows. Every member of the family that does not vanish on Bianchi I thus has a growing homogeneous mode for any direction of the shear, even though for $r^2=9$ and $\cos(3\vartheta)=0$ the rates of the diagonal modes remain undetermined at this order.

As an independent check, we also integrated the full non-linear equations \labelcref{eq:equationsA,eq:equationsB} numerically in three cases, two for the theory of \cite{Pookkillath:2020iqq,BeltranJimenez:2020lee} with two equal scale factors and different sizes of the cubic term and of the shear, and one for another theory and direction, with a complex pair of roots, and read the six rates $\pm\gamma$ from the evolution of nearby solutions over a short time. The rates obtained in this way agree with \labelcref{eq:ratesA,eq:ratesB} to within 0.3 percent, once each double root is compared with the mean of the two rates into which it splits\footnote{In units with $\Mp=H_0=1$, the values of $(\beta,c_A,c_B,\epsilon,\vartheta)$ in the three cases are $(1,-6,0,10^{-5},\pi)$, $(10^{-3},-6,0,10^{-4},\pi)$ and $(0.3,2,5,10^{-5},1.1)$, and we integrate with a relative tolerance of $10^{-11}$ over a time $2/\gamma_{\rm max}$, with $\gamma_{\rm max}$ the largest real part of the predicted rates, evaluated at the middle of this interval.}, which also confirms, in these cases, that the three variables $(H,\dot\psi_+,\dot\psi_-)$, the first one included, are propagating modes of the system.

\subsection{Interpretation and regime of validity}
\label{sec:interpretation}

Before drawing conclusions from these rates, we need to understand what their behavior in the isotropic limit means. Since they are proportional to $1/\sqrt{\epsilon}$, they diverge there, and this divergence is a direct consequence of the vanishing of the kinetic matrix on FLRW, for which the literature offers two readings.
\begin{itemize}
	\item In the first one, put forward in \cite{DeFelice:2010hg} and, similarly, in \cite{Pookkillath:2020iqq}, a mode whose kinetic term vanishes in the isotropic limit while its mass term does not is regarded as a mode that becomes infinitely heavy.
	\item In the second one, the authors of \cite{BeltranJimenez:2020lee} argue instead that the canonical normalization of such a mode makes its interactions diverge, so that the FLRW solutions are strongly coupled and lie on a singular surface in phase space.
\end{itemize}
The spring of \Cref{sec:rates} may help to see how both readings arise from the same fact. As the mass on the spring is reduced, its frequency grows without bound. In field theory, a mode of this kind is described as infinitely heavy, even if its inertia, as here, goes to zero. This is the first reading. At the same time, a variable whose kinetic coefficient vanishes has to be rescaled by a diverging factor before it can be normalized canonically, and this factor then reappears in all of its interactions, which leads to the second reading.

Our results are compatible with both descriptions and do not decide between them. On the one hand, the frequencies and the rates of the extra modes diverge as $\epsilon\to0$, as those of a mode with a diverging mass. On the other hand, $\cK$ is linear in the shear, so that the linearized equations that lead to \labelcref{eq:ratesA,eq:ratesB} hold only for perturbations of the shear that are small compared with the background shear itself. This range shrinks to zero in the isotropic limit, where the perturbative expansion around FLRW ceases to be valid, in line with \cite{BeltranJimenez:2020lee}. In any case, \labelcref{eq:ratesA,eq:ratesB} show that, for any small but finite anisotropy, the background is linearly unstable on a time scale much shorter than the Hubble time, and, with the off-diagonal components of \Cref{sec:comparison} and their rates \labelcref{eq:offdiaggamma} included, this is so for every theory of the cubic family that does not vanish on Bianchi I.

Let us also stress that the growth found here is a classical instability of the homogeneous equations. For this reason, we did not need the inhomogeneous modes to find it, whereas they are needed to assess the quantum instability usually associated with ghosts.

We can now check, as announced in \Cref{sec:rates}, whether the rates are large enough to justify freezing the coefficients, i.e., whether $|\gamma|\gg H_0$. By \labelcref{eq:ratesA}, this condition reads
\begin{equation}
	\left|\frac{\cT}{4\,\beta\,c_AH_0^4\,\epsilon\,\nu}\right| \gg 1 .
	\label{eq:freezing}
\end{equation}
For fixed couplings and a root $\nu\neq0$, it holds when the anisotropy is small enough. For a given shear, however, it fails close to the theories with $\cT=0$, so that $\cT\neq0$ alone does not suffice. We should also keep in mind that our background \labelcref{eq:background} is the vacuum de Sitter solution with a small shear. The rates thus describe the instability near these backgrounds, and they do not replace a separate analysis of inflationary histories \mbox{with a time-dependent Hubble rate.}

A last question is how seriously the higher-curvature terms should be taken. If the cubic term in \labelcref{eq:action} is understood as the first correction of an effective field theory (EFT), it is suppressed by a cutoff scale $M$, with
\begin{equation}
	M^4 \sim \frac{\Mp^4}{|\beta|} .
	\label{eq:cutoff}
\end{equation}
Here, the couplings $c_A$ and $c_B$ that fix the shape of the density are held fixed and of order one, since only the products $\beta c_A$ and $\beta c_B$ enter the action. The theory can then only be trusted for $H_0\ll M$ and for processes below that scale. In this case, the d.o.f. brought by the higher derivatives are spurious, in the sense that they are artifacts of the truncation, and a perturbative reduction of the derivative order removes them, as shown explicitly in \cite{Glavan:2024cfs} at first order in the coupling for a term cubic in the Riemann tensor. The modes found here are of this kind, since, when GR dominates, \labelcref{eq:ratesA,eq:cutoff} give
\begin{equation}
	\frac{|\gamma|}{M} \sim \frac{M}{H_0\sqrt{\epsilon}}
	\label{eq:abovecutoff}
\end{equation}
up to factors of order one, so that their rates lie above the cutoff by a large factor. In that regime, the instability is thus an artifact of using the truncated theory beyond \mbox{its range of validity.}

The situation is different when the higher-curvature terms are taken at face value and are as important as the Einstein-Hilbert term, $|\beta|H_0^4\sim\Mp^4$, which is the regime of geometric inflation \cite{Arciniega:2018fxj,Arciniega:2018tnn,Edelstein:2020nhg}. There, no cutoff is available to discard the extra modes, and the instability of the cubic theory is physical. The same distinction between the two regimes has been made for the black holes of Einsteinian cubic gravity \cite{DeFelice:2023vmj,Bueno:2023jtc}. Our conclusion, however, concerns the cubic term on its own, since it has been suggested in \cite{Cano:2020oaa} that the instabilities found on anisotropic backgrounds could disappear once the whole tower of higher-curvature terms is considered, a possibility that our analysis does not address.

Before leaving the polynomial densities, let us take a step back and see what we have learned. In \Cref{sec:tensor}, we split the cosmological gravities into two branches. In the first one, the anisotropies carry extra modes already on FLRW, as for the oscillator of Pais and Uhlenbeck. The second one, to which the theories whose tensor modes have second-order equations in the homogeneous limit belong, looks healthier, since its extra modes are invisible there. The trace lemma, however, left their kinetic terms without a definite sign next to FLRW, and the cubic family has now shown what this leads to. For a small shear in any direction, every member of the family that does not vanish on Bianchi I has a homogeneous mode that grows on a time scale much shorter than the Hubble time, at a rate that diverges in the isotropic limit, where the kinetic terms vanish. The instability found in \cite{Pookkillath:2020iqq,BeltranJimenez:2020lee} for the cubic theory of geometric inflation is thus shared by the whole family. In other words, in the cubic family, the second branch only hides the extra modes on FLRW, and a small anisotropy is enough to bring them back as a growing mode.

\section{Non-polynomial quasitopological cosmologies}
\label{sec:nonpoly}

The trace lemma assumes that the Hessian is differentiable at FLRW, which is always the case for polynomial densities. To see what happens when this assumption fails, let us finally leave the polynomial densities. The four-dimensional quasitopological gravities constructed in \cite{Bueno:2025zaj,Borissova:2026wmn} are not polynomial in the curvature, so that \Cref{prop:lovelock} does not apply to them. Their cosmology was studied in \cite{Borissova:2026klg}, where the Friedmann equation is replaced by one in which a function of $H^2$ that characterizes the theory takes the place of $H^2$, so that they are cosmological gravities as well. By construction, their equations are of second order on spacetimes with spherical symmetry and, more generally, on those with plane symmetry, i.e., invariant under the translations and rotations of a family of planes, as FLRW is. A Bianchi I metric is invariant under all spatial translations, but by \labelcref{eq:BI} it is invariant under the rotations around the axis of $x_3$ only when $a_1=a_2$, and similarly for the other two axes. We refer the reader to \cite{Bueno:2025zaj,Borissova:2026wmn,Borissova:2026klg} for further details. In the first of these works, the behavior of the rational terms away from spherical symmetry was left open, in particular whether their denominators can vanish. We therefore evaluate two examples on generic Bianchi I backgrounds, for which the eigenvalues of \Cref{sec:eigen} make the computation short.

\subsection{The two densities on Bianchi I}
\label{sec:npdensities}

Both examples are built from rational functions of invariants of the Weyl tensor and of the traceless part of the Ricci tensor,
\begin{equation}
	Z_{\mu\nu} \equiv R_{\mu\nu}-\frac{1}{4}\,g_{\mu\nu}R .
	\label{eq:Zdef}
\end{equation}
As we saw before \labelcref{eq:invariants}, the Ricci tensor is diagonal in the orthonormal frame adapted to the axes and has the vertex sums of \labelcref{eq:invRic} as entries, so that the eigenvalues of the traceless Ricci tensor are
\begin{equation}
	z_a = \sum_{b\neq a}\lambda_{ab}-\frac{R}{4} ,
	\label{eq:npeigen}
\end{equation}
while by \labelcref{eq:weyleigen} the Weyl tensor has the eigenvalues $y_i/2$, with $y_i$ as in \labelcref{eq:Byi}.

Besides $C_3$, defined in \labelcref{eq:ABb}, the two examples involve three more invariants. To evaluate them, we count the planes as for \labelcref{eq:invariants}, with the Weyl eigenvalues $y_i/2$ in place of the edges and the $z_a$ in place of the vertex sums, and we find that they are again polynomials in the edges,
\begin{subequations}
	\label{eq:npinvariants}
	\begin{align}
		C_2 &\equiv C_{\mu\nu\rho\sigma}C^{\mu\nu\rho\sigma} = 2\sum_iy_i^2, \label{eq:npinvariantsA}\\
		Z_n &\equiv Z\indices{^{\mu_1}_{\mu_2}}Z\indices{^{\mu_2}_{\mu_3}}\cdots Z\indices{^{\mu_n}_{\mu_1}} = \sum_az_a^n, \label{eq:npinvariantsB}\\
		C_{ZZ} &\equiv C\indices{_{\mu\nu}^{\rho\sigma}}Z\indices{^\mu_\rho}Z\indices{^\nu_\sigma} = \sum_iy_i\left(z_0z_i+z_jz_k\right). \label{eq:npinvariantsC}
	\end{align}
\end{subequations}
\Cref{tab:summary} gathers our two examples, together with the polynomial densities of the previous sections, so that we can compare the behavior of their Hessians. The first one is the cubic density $\cZ_{(3)}$ constructed in \cite{Bueno:2025zaj}, which reads
\begin{subequations}
	\label{eq:densities}
	\begin{align}
		\cZ_{(3)} &= \frac{R^3}{144}+\frac{R\,C_2}{8}-\frac{R\,Z_2}{4}+\frac{5}{2}C_3+3C_{ZZ}+Z_3+\frac{9}{2}\,\frac{C_3\,Z_3\,C_2}{\cD}, \label{eq:densitiesA}\\
		\cD &\equiv C_{ZZ}C_2-2C_3Z_2 . \label{eq:denominator}
	\end{align}
\end{subequations}
The second one is the action of \cite{Borissova:2026wmn} whose spherical vacuum solution is the Hayward metric \cite{Hayward:2005gi}, a black hole without a central singularity, and it reads
\begin{equation}
	S_{\rm Hay} = \int d^4x\sqrt{-g}\left[h_2(\cP)-h_3(\cP)\,\cE+h_4(\cP)\left(R+4\cE-2\cP\right)+2h_4'(\cP)\left(\cE^2-\cQ\right)\right],
	\label{eq:hayward}
\end{equation}
where $h_4'\equiv dh_4/d\cP$. It is built from the densities $\cP$, $\cE$ and $\cQ$, with
\begin{subequations}
	\label{eq:haydensities}
	\begin{align}
		\cP &= \frac{R}{12}+\frac{C_3}{C_2}+\frac{Z_3\,C_3}{\cD}, \label{eq:densitiesB}\\
		\cE &= -\frac{R}{6}+\frac{C_3}{C_2}, \label{eq:haydensitiesA}\\
		\cQ &= \frac{R^2}{72}+\frac{Z_2}{6}-\frac{R\,C_3}{6\,C_2}+\frac{C_3^2}{2\,C_2^2}-\frac{C_2\,C_{ZZ}}{12\,C_3} . \label{eq:haydensitiesB}
	\end{align}
\end{subequations}
The first of them contains the same denominator $\cD$ as $\cZ_{(3)}$, and the three functions are
\begin{subequations}
	\label{eq:hayfunctions}
	\begin{align}
		h_2(\cP) &= \frac{2\cP\left(1-3\ell^2\cP\right)}{\left(1-\ell^2\cP\right)^2}, \label{eq:hayfunctionsA}\\
		h_3(\cP) &= \frac{4}{\left(1-\ell^2\cP\right)^2}, \label{eq:hayfunctionsC}\\
		h_4(\cP) &= 1-\frac{\ell^2\cP}{1-\ell^2\cP}+2\ell^2\cP\ln\frac{1-\ell^2\cP}{\cP} . \label{eq:hayfunctionsB}
	\end{align}
\end{subequations}
Here $\ell$ is the regularization length, i.e., the length scale that makes the core of the Hayward metric regular. This is the action (121) of \cite{Borissova:2026wmn} with their functions (159)-(161).\footnote{\looseness=-1 Strictly speaking, the argument of the logarithm in \labelcref{eq:hayfunctionsB} has dimensions of a length squared, so that it hides a reference length, which we have set to one. Changing this length adds to $h_4$ a term proportional to $\cP$, which amounts to changing the integration constant $\Lambda'$ of their (111). Since such a term does not affect $h_2$, $h_3$ or the Hayward solution and only shifts $h_4'$ by a constant, all it does in \labelcref{eq:Haylimit} is move the points where the limit vanishes. We therefore follow them and take $\Lambda'=0$, with the logarithm written as in \labelcref{eq:hayfunctionsB}.} Our $\cE$, $\cQ$ and $\cP$ are their densities $\mathcal{H}$, $\mathcal{T}$ and $\mathcal{P}$ of (55), (63) and (64), renamed because our $\cH$ and $\cT$ are already taken, and $R+4\cE-2\cP$ is their density (65), written in a simpler form. In this comparison, their invariant built from two Ricci tensors and one Weyl tensor is $-C_{ZZ}$.

\begin{table}[t]
	\centering
	\renewcommand{\arraystretch}{1.5}
	\footnotesize
	\begin{tabular}{>{\raggedright\arraybackslash}p{3.0cm} >{\raggedright\arraybackslash}p{2.7cm} >{\raggedright\arraybackslash}p{5.6cm} >{\raggedright\arraybackslash}p{2.1cm}}
		\toprule
		\textbf{Density} & \textbf{At or near FLRW} & \textbf{On generic Bianchi I} & \textbf{Two equal scale factors} \\
		\midrule
		Constant, $R$ and $\cG$ & Zero & Zero & Zero \\
		Weyl squared & $\chi_{\rm d}+2\chi_{\rm o}=0$, $\chi_{\rm d}-\chi_{\rm o}=4$ & The same constant matrix, of rank 2 & Not zero \\
		Function of $R$ and $\cG$ & Rank 1, with $\chi_{\rm d}=\chi_{\rm o}$ & Rank 2 & Rank 2 \\
		Cubic family of the second branch \labelcref{eq:twocouplings} & Zero & Rank 3; close to FLRW, linear in the anisotropy and traceless & Not zero \\
		$\cZ_{(3)}$ of \cite{Bueno:2025zaj} & Zero as the limit along a generic line & Rank 3; close to FLRW, grows linearly with the anisotropy along a generic line, but is neither linear in the deviations nor traceless; diverges along the lines with one $y_i=0$ for $\dot H\neq0$ & Zero along the directions that keep the equality \\
		Hayward action \labelcref{eq:hayward} of \cite{Borissova:2026wmn} & Not defined in general, since the limit depends on the direction & Rank 3; finite along fixed straight lines that approach an FLRW point with $0<H^2<\ell^{-2}$; diverges at Minkowski along the lines with $\cP>0$ & Zero along the directions that keep the equality \\
		\bottomrule
	\end{tabular}
	\caption{Matrix of the second derivatives of the densities considered in this work with respect to the time edges, which has the same rank and signs as the acceleration Hessian \labelcref{eq:hessian}. A vanishing Hessian removes the fourth derivatives, and for the densities of this table the third derivatives then cancel as well, as checked after \labelcref{eq:LRS} for the last two. Where it does not vanish, its rank counts the combinations of the scale factors whose equations are of fourth order, but not necessarily the physical d.o.f. left by the constraints. The ranks are those of generic functions and couplings, and they can be smaller in special cases.}
	\label{tab:summary}
\end{table}

As we saw at the beginning of this section, both densities should give second-order equations on a Bianchi I background with two equal scale factors, since it has plane symmetry. We start by checking that they keep this promise. For $a_1=a_2$, we have $\lambda_{01}=\lambda_{02}$ and $H_1=H_2$, so that $y_1=y_2=-y_3/2$ by \labelcref{eq:Byi}. Hence, $C_3/C_2=-y_1$ and $C_2C_{ZZ}/C_3$ are polynomials, while $\cD$ and $Z_3$ are both proportional to $(\lambda_{01}-\lambda_{13})^2$, so that the rational terms of both densities reduce to polynomials,
\begin{subequations}
	\label{eq:LRS}
	\begin{align}
		\cZ_{(3)} &= 6H_1^3\left(H_1^3-2H_1^2H_3-2H_1\lambda_{01}+4H_3\lambda_{01}+H_1\lambda_{03}\right), \label{eq:LRSa}\\
		\cP &= H_1^2, \label{eq:LRSb}
	\end{align}
	and the same happens for $\cE$ and $\cQ$, whose expressions we omit because we will not need them below. Both Lagrangians are then affine in the accelerations. As we saw in \Cref{sec:hessian}, this is enough for a single variable, but here we have two, $a_1$ and $a_3$. In the equation of $a_1$, the accelerations $\dot H_1$ and $\dot H_3$, which enter through $\lambda_{01}$ and $\lambda_{03}$, give terms with $\ddot H_3$, i.e., with the third derivative of $a_3$, and for $\cZ_{(3)}$ their coefficient is proportional to
	\begin{equation}
		\frac{\partial^2\cZ_{(3)}}{\partial H_3\,\partial\lambda_{01}}-\frac{\partial^2\cZ_{(3)}}{\partial H_1\,\partial\lambda_{03}} = 24H_1^3-24H_1^3 = 0 ,
		\label{eq:LRSc}
	\end{equation}
\end{subequations}
where we have used \labelcref{eq:LRSa}. The same happens in the equation of $a_3$, as well as for the Hayward action, for which both derivatives are equal to $4H_1h_4'(H_1^2)$. These third derivatives thus cancel, and the equations are indeed of second order. The catch is that, on such a background, their Hessian vanishes along the two directions that preserve the equality, while its entry along the direction that breaks it is in general different from zero, so that such a perturbation already has equations of fourth order. On generic Bianchi I backgrounds, the Hessian \labelcref{eq:hessian} of both densities has rank three, as we shall see below, so that the equations are of fourth order, just as \Cref{prop:lovelock} showed for every polynomial density that does not reduce to the Lovelock ones there.\enlargethispage{1\baselineskip}

\subsection{Smoothness and the Hessian near FLRW}
\label{sec:npsmooth}

So far, these two densities behave much like the polynomial ones. The difference lies close to FLRW, where they turn out not to be smooth. To see this, we move away from a point of FLRW along a straight line in the space of the six edges, with deviations $\delta\lambda_{ab}$ as in the proof of \Cref{lem:trace}. Since FLRW is conformally flat, the Weyl eigenvalues $y_i/2$ vanish there, so that the $y_i$ are of first order in the deviations, while the $z_a$ are in general not small. By \labelcref{eq:npinvariants}, $C_2$ is then of second order, and so is $C_{ZZ}$, whose first-order term is proportional to $\sum_iy_i=0$ because the three spatial $z_i$ coincide on FLRW by isotropy. By \labelcref{eq:W3yi}, $C_3$ is cubic in the $y_i$ and thus in general of third order, and so is $\cD$, whose leading term $-2C_3Z_2$ changes sign when the deviations do. At a de Sitter point, where the $z_a$ vanish as well, $\cD$ is instead of fifth order, but it is then a homogeneous polynomial of odd degree in the deviations, with the same property. In both cases, $\cD$ thus changes sign across every FLRW point, so that it vanishes on a hypersurface through it, where both densities may have poles.

Whether these zeros are poles depends on the numerators, which could vanish there as well. For $\cZ_{(3)}$, we can settle this question by moving away from the FLRW point through the time edges alone, i.e., by keeping the three space edges at their value $Y$ and taking $\lambda_{0i}=X+y_i$, with $\sum_iy_i=0$, so that the $y_i$ are those of \labelcref{eq:Byi}. In this case, \labelcref{eq:densitiesA,eq:denominator} reduce to
\begin{equation}
	\cZ_{(3)} = 6Y^2\left(3X-Y\right)+\frac{36\,\dot H^2}{\cD}\prod_{i<j}\left(y_i-y_j\right)^2, \qquad \cD = 4\dot H\,S_2^2-\left(12\dot H^2+2S_2\right)S_3 ,
	\label{eq:Z3slice}
\end{equation}
where $S_n=\sum_iy_i^n$ and $\dot H=X-Y$ is the value at the FLRW point. For $\dot H\neq0$, the numerator of the rational term vanishes only when two of the $y_i$ coincide, so that every zero of $\cD$ with three different $y_i$ is a pole, and we only have to find the zeros of $\cD$. Close to FLRW, its second term, of third order in the deviations, dominates the first one, of fourth order, so that along any fixed direction with $S_3\neq0$ the sign of $\cD$ is that of $-\dot H^2S_3$, with $S_3=3y_1y_2y_3$. This sign changes with that of $y_2$ inside the region $y_1>y_2>y_3$, which is connected and contains no zero of the numerator, so that $\cD$ vanishes there at points arbitrarily close to FLRW, and these points are poles of $\cZ_{(3)}$. Every de Sitter point is a limit of FLRW points with $\dot H\neq0$, and the poles come arbitrarily close to it as well. Hence, $\cZ_{(3)}$ is not even continuous at FLRW. Away from its poles, however, it is smooth, so that its Hessian is defined along every straight line from the FLRW point that avoids them, and we can ask how it behaves as we approach FLRW along such a line.

The Hayward action is not smooth near FLRW either, although partly for other reasons. The logarithm in \labelcref{eq:hayfunctionsB} makes it real only for $0<\cP<\ell^{-2}$, and $\cP$, which contains the denominator $\cD$, leaves this interval close to the zeros of $\cD$. Where the action is real, $\cQ$ still has poles on the three hyperplanes $y_i=0$, on which $C_3$ vanishes, since it contains the ratio $C_2C_{ZZ}/C_3$. Finally, the ratio $C_3/C_2$ of $\cP$ and $\cE$ vanishes at FLRW, but its slope along a straight line from FLRW is not a linear function of the direction of the line, so that it is continuous there without being differentiable. Unlike the poles, which we can avoid, this property affects every line that approaches FLRW, and we will have to deal with it when we compute the Hessian of the Hayward action after \labelcref{eq:Z3exception}.

We can now come back to the question that opened \Cref{sec:nonpoly}, i.e., what happens to the trace lemma when the Hessian is not differentiable at FLRW. For $\cZ_{(3)}$, the Hessian tends to zero along a generic straight line that approaches FLRW and grows linearly with the anisotropy along it, as for the polynomial theories of the second branch, but its first-order term is neither linear in the deviations nor traceless. We can see this on a line that starts at a de Sitter point with $Y=H_0^2$,
\begin{subequations}
	\label{eq:Z3linepair}
	\begin{equation}
		(\lambda_{01},\lambda_{02},\lambda_{03}) = (Y+s,\,Y+s/2,\,Y), \qquad (\lambda_{23},\lambda_{31},\lambda_{12}) = (Y,\,Y+s/2,\,Y),
		\label{eq:Z3lineA}
	\end{equation}
	which avoids the poles, and along which the Hessian is exactly
	\begin{equation}
		\frac{\partial^2\cZ_{(3)}}{\partial\lambda_{0i}\,\partial\lambda_{0j}} = s\begin{pmatrix} 12 & -9 & 0 \\ -9 & 6 & 0 \\ 0 & 0 & -12 \end{pmatrix} .
		\label{eq:Z3line}
	\end{equation}
\end{subequations}
This matrix has rank three, and its trace, $6s$, does not vanish. The symmetry argument of the trace lemma needs a first-order term that is linear in the deviations, and this is precisely what the non-differentiable Hessian of $\cZ_{(3)}$ lacks.

The linear growth has one exception, the lines on which one of the $y_i$ vanishes. On them, $C_3$ vanishes and $\cD$ reduces to $C_{ZZ}C_2$, which is of fourth order and in general different from zero, so that these lines avoid the poles. They pass, however, very close to the poles. As we saw before \labelcref{eq:Z3slice}, the leading term of $\cD$ is $-2C_3Z_2$, with $C_3=6y_1y_2y_3$ by \labelcref{eq:W3yi}. On a line with $y_3=0$, $\cD$ is of fourth order. Moving away from the line, however, changes $C_3$ at the rate $6y_1y_2$, of second order, so that $\cD$ vanishes at a distance of second order from it, i.e., the hypersurface $\cD=0$ is tangent to the line at the FLRW point. The Hessian also contains derivatives that point away from the line, and it is sensitive to these nearby poles. At an FLRW point with $\dot H\neq0$, the leading term of the Hessian comes from the second derivative of the rational term of \labelcref{eq:densitiesA} with respect to $C_3$, and we find
\begin{equation}
	\frac{\partial^2\cZ_{(3)}}{\partial\lambda_{0i}\,\partial\lambda_{0j}} \approx \frac{18\,Z_2Z_3C_2}{\cD^2}\,\frac{\partial C_3}{\partial\lambda_{0i}}\,\frac{\partial C_3}{\partial\lambda_{0j}} ,
	\label{eq:Z3exception}
\end{equation}
which grows like the inverse square of the anisotropy instead of vanishing, because $C_2$ and the derivatives of $C_3$ are of second order on these lines. At a de Sitter point, where $Z_2$ and $Z_3$ vanish as well, this term is of first order and there is no such growth.

If we consider the FLRW points with $0<H^2<\ell^{-2}$, where \labelcref{eq:LRSb} gives $\cP=H^2$ inside the interval in which the action is real, the Hessian of the Hayward action behaves differently. When such a point is approached along a line that avoids the poles, this Hessian tends to a finite limit that in general depends on the direction. On the line \labelcref{eq:Z3lineA}, for instance, we find
\begin{subequations}
	\addtocounter{parentequation}{-2}\edef\theparentequation{\thesection.\arabic{parentequation}}\setcounter{equation}{2}
	\begin{equation}
		\lim_{s\to0}\frac{\partial^2\cL_{\rm Hay}}{\partial\lambda_{0i}\,\partial\lambda_{0j}} = \frac{h_4'(Y)}{4}\begin{pmatrix} -25 & 24 & -1 \\ 24 & -23 & 1 \\ -1 & 1 & 4 \end{pmatrix} ,
		\label{eq:Haylimit}
	\end{equation}
\end{subequations}\addtocounter{equation}{1}%
where $\cL_{\rm Hay}$ is the term in square brackets in \labelcref{eq:hayward}. The determinant of this matrix, $-h_4'(Y)^3/16$, vanishes only together with $h_4'(Y)$, and its first two diagonal entries differ. Whenever $h_4'(Y)\neq0$, the limit thus has rank three, and it changes when we exchange the axes 1 and 2. At a de Sitter point, the limit is always proportional to $h_4'(H^2)$, and it vanishes together with this derivative, as well as in the limit $\ell\to0$, in which the action reduces to that of GR.

This finite limit may come as a surprise, given that $C_3/C_2$ is not differentiable at FLRW, and its second derivatives grow like the inverse of the deviations. The reason is that the rational term of $\cP$ can be written as
\begin{equation}
	\frac{Z_3C_3}{\cD} = \frac{Z_3}{C_2C_{ZZ}/C_3-2Z_2} ,
	\label{eq:Z3W3D}
\end{equation}
so that the densities of \cite{Borissova:2026wmn} depend on the edges through the smooth invariants $R$, $Z_2$ and $Z_3$ and through only two functions that are not differentiable at FLRW, $C_3/C_2$ and $C_2C_{ZZ}/C_3$, both of first order in the deviations. At the FLRW points with $H\neq0$ and $\dot H\neq0$, the derivatives of the action with respect to these two functions vanish, so that their diverging second derivatives come multiplied by a factor of first order, and the product stays finite. At a de Sitter point, where $Z_2$ and $Z_3$ vanish as well, $C_2C_{ZZ}/C_3$ is of second order with bounded second derivatives, and the same argument holds with $Z_3C_3/\cD$ in its place, as this ratio is then of first order.

We have left out the points with $H=0$, where $\cP$ vanishes, because $h_4$ in \labelcref{eq:hayfunctionsB} contains a term $\cP\ln\cP$, which is not smooth at $\cP=0$. At Minkowski spacetime, for instance, all the edges, and with them $\cP$, are of first order in the deviations, and along the lines with $\cP>0$ the Hessian diverges logarithmically as the anisotropy goes to zero.

Our results concern two examples and not the whole class, since we have not evaluated the resummed towers of \cite{Bueno:2025zaj}, and, as noted there, densities with the same spherical reduction may differ on less symmetric metrics. In addition, the absence of a trace lemma means that we have no general statement about the signs of their kinetic terms. What the direction-dependent Hessian implies for the perturbations of FLRW itself, and whether the Hayward theory has a quadratic action there, are open questions. Nevertheless, both examples lead to the same picture. On generic Bianchi I backgrounds, these two densities behave as the polynomial ones, with equations of fourth order arbitrarily close to FLRW, and they fail to be smooth at the FLRW points themselves, where their singularities accumulate.

\section{Conclusions and outlook}
\label{sec:conclusions}

This work was conceived to address a simple question, i.e., whether the second-order character that defines cosmological gravities on FLRW backgrounds leaves any trace once the background is slightly anisotropic. Since the pathologies found so far had shown up one theory at a time, a large part of our motivation was to find out whether they are shared by the whole class. To address both questions, we have worked within the homogeneous sector, where the curvature of a Bianchi I metric is encoded in six eigenvalues and the order of the equations becomes a property of symmetric polynomials in them.

In \Cref{sec:setup}, we showed that every polynomial invariant of the Riemann tensor is a polynomial in those eigenvalues that is symmetric under the permutations of the four frame labels, and that the order of the equations is decided by its second derivatives with respect to the three eigenvalues that contain the accelerations. Hence, the polynomial densities with second-order equations on generic Bianchi I backgrounds reduce there to the Lovelock ones, the counterpart of Lovelock's theorem within the homogeneous sector. In other words, there is no free lunch on Bianchi I, and every polynomial cosmological gravity that does not reduce to them there has fourth-order equations on these backgrounds.

In \Cref{sec:nearIso}, we studied how the extra modes behave near isotropy, after checking that the eigenvalues recover the known conditions for second-order Friedmann equations. On FLRW, the Hessian has two entries, whose difference $\chi_{\rm d}-\chi_{\rm o}$ we identified with the coefficient of the four-derivative term of the tensor perturbations in the homogeneous limit. This difference separates two branches. In the first one, the anisotropies obey fourth-order equations on the FLRW backgrounds where this difference does not vanish. In the second one, their kinetic terms vanish on FLRW, and at first order in the anisotropy their kinetic matrix is traceless, with a vanishing volume entry. This property, the trace lemma, follows from the permutation symmetry alone and holds at any order in the curvature \mbox{for polynomial densities.}

\looseness=-1 In \Cref{sec:instability}, we made the second branch quantitative for the cubic family, which on Bianchi I depends on two couplings only, one of which does not enter the FLRW cosmology. The kinetic matrix \labelcref{eq:kinetic} and the rates \labelcref{eq:ratesA,eq:ratesB} show that one homogeneous mode grows at a rate proportional to $1/\sqrt{\epsilon}$, of order $H_0/\sqrt{\epsilon}$ when the cubic term dominates. With the off-diagonal components of the metric and their rates \labelcref{eq:offdiaggamma} included, this holds for every member of the family that does not vanish on Bianchi I and for any direction of the shear. The cubic theory of geometric inflation is one point of the family, and our expressions reproduce the background, the degeneracy and the leading mass terms known for it \cite{Pookkillath:2020iqq,BeltranJimenez:2020lee}. Our analysis is homogeneous and linear, with frozen coefficients, and the numerical integration of the full equations confirms its rates in the cases tested. Whether this instability should worry us depends on how the higher-curvature terms are used. Its rates diverge in the isotropic limit because the kinetic terms vanish on FLRW, which can be read as a mode that becomes infinitely heavy or as strong coupling. The instability is thus physical when the higher-curvature terms are used at full strength, as in geometric inflation, and not when they are small corrections within an EFT. This statement concerns the cubic term alone, and the effect of the whole tower of higher-curvature terms is still an open question.

Finally, in \Cref{sec:nonpoly}, we evaluated two non-polynomial quasitopological densities, to see what happens when the Hessian is not differentiable at FLRW. As their construction guarantees, they have second-order equations when two scale factors coincide, but their equations are of fourth order on generic Bianchi I backgrounds. They are also not smooth at FLRW and have singularities arbitrarily close to it, so that the trace lemma does not apply to them, and the Hessian of the cubic one is indeed not traceless next to FLRW. This result concerns two densities and not the resummed theories, and it does not amount to a statement about their stability, since we have no general statement about the signs of their kinetic terms. It does indicate, however, that the second-order character of these cosmologies is a property of the isotropic background and of its extension with two equal scale factors, and that, beyond these two cases, it is safer not to take it for granted.

Several directions are left open. The most direct one is the study of the inhomogeneous perturbations of the cubic family on Bianchi I backgrounds, along the lines of \cite{Pookkillath:2020iqq}. These perturbations are known only for one theory of the family, and they would tell whether the two couplings found here also organize the full spectrum. Another direction is the extension of \Cref{sec:instability} to the densities of the second branch at higher order, such as the quartic ones constructed in \cite{Cano:2020oaa}. For them, the trace lemma already fixes the sign structure, and what remains to be shown is whether their kinetic matrix is different from zero at first order. Concerning the non-polynomial theories, the behavior of the resummed towers on Bianchi I and the quadratic action around FLRW deserve \mbox{a dedicated analysis.}

Taken together, our results show that what was known theory by theory about the cosmological gravities near isotropy can be understood within a single formalism in the homogeneous sector. In this way, the two behaviors known from examples fall under one criterion, and the sign structure of the kinetic terms is traced back to a permutation symmetry. We hope that the eigenvalue description used here, which turns the question of how these theories behave near isotropy into a problem about symmetric polynomials, will also be useful in the open directions mentioned above, and perhaps spare someone else a few pages of tensor algebra.

\acknowledgments

We thank Antonio De Felice for reading the manuscript, for his detailed comments and for independently checking several of its results.

\clearpage
\section*{Appendices}
\appendix
\crefalias{section}{appsec}

\section{Cubic invariants and couplings}
\label{app:cubic}

In this appendix, we give the details of the cubic computations of \Cref{sec:secondorder,sec:cubicfamily}. All of them follow from a single table, which gives the value of each invariant \labelcref{eq:basis} on Bianchi I. By \Cref{lem:symmetry}, this value is a symmetric cubic polynomial in the edges, and therefore a combination of the six cubic graphs of \Cref{fig:graph}, each of them summed over all its placements on the four vertices. In analogy with the quadratic sums \labelcref{eq:graphsums}, we call these sums $S_{\rm t}$ for the triple edge, $S_{\rm dt}$ and $S_{\rm do}$ for a double edge with a touching or an opposite edge, $S_\triangle$ for the triangle, $S_\star$ for the star and $S_{\rm p}$ for the path. \Cref{tab:cubicgraphs} collects the coefficients, which we have obtained by inserting the frame components \labelcref{eq:frame} into each invariant and summing over the frame labels.

\begin{table}[b]
	\centering
	\renewcommand{\arraystretch}{1.3}
	\setlength{\tabcolsep}{3.8pt}
	\begin{tabular}{l*{6}{>{\centering\arraybackslash}p{5.6em}}}
		\toprule
		 & \small\textbf{Triple}\newline\textbf{edge} & \small\textbf{Double and}\newline\textbf{touching} & \small\textbf{Double and}\newline\textbf{opposite} & \small\textbf{Triangle} & \small\textbf{Star} & \small\textbf{Path} \\
		 & $S_{\rm t}$ & $S_{\rm dt}$ & $S_{\rm do}$ & $S_\triangle$ & $S_\star$ & $S_{\rm p}$ \\
		\midrule
		$I_1$ & $8$ & $24$ & $24$ & $48$ & $48$ & $48$ \\
		$I_2$ & $4$ & $8$ & $4$ & $12$ & $12$ & $8$ \\
		$I_3$ & $2$ & $3$ & $0$ & $0$ & $6$ & $0$ \\
		$I_4$ & $8$ & $8$ & $8$ & $0$ & $0$ & $0$ \\
		$I_5$ & $2$ & $2$ & $0$ & $6$ & $0$ & $2$ \\
		$I_6$ & $4$ & $2$ & $0$ & $0$ & $0$ & $0$ \\
		$I_7$ & $8$ & $0$ & $0$ & $0$ & $0$ & $0$ \\
		$I_8$ & $0$ & $0$ & $0$ & $6$ & $0$ & $0$ \\
		\bottomrule
	\end{tabular}
	\caption{Value of the cubic invariants \labelcref{eq:basis} on Bianchi I. Each column is one of the cubic graphs of \Cref{fig:graph}, summed over its $6$, $24$, $6$, $4$, $4$ and $12$ placements, respectively, and each row gives the coefficients of one invariant.}
	\label{tab:cubicgraphs}
\end{table}
All the rows can also be obtained by hand. By \Cref{lem:symmetry}, we can work as in Euclidean signature, where the Ricci tensor is diagonal, with the vertex sums of \labelcref{eq:invRic} as entries, and the only components of the Riemann tensor are $R_{abab}=-R_{abba}=\lambda_{ab}$. The first six invariants then read
\begin{subequations}
	\label{eq:cubicrows}
	\begin{align}
		I_1 &= 8\bigg(\sum_{a<b}\lambda_{ab}\bigg)^3, & I_2 &= 2\bigg(\sum_{a<b}\lambda_{ab}\bigg)\sum_a\bigg(\sum_{b\neq a}\lambda_{ab}\bigg)^2, \label{eq:cubicrowsA}\\
		I_3 &= \sum_a\bigg(\sum_{b\neq a}\lambda_{ab}\bigg)^3, & I_4 &= 8\bigg(\sum_{a<b}\lambda_{ab}\bigg)\bigg(\sum_{a<b}\lambda_{ab}^2\bigg), \label{eq:cubicrowsB}\\
		I_5 &= 2\sum_{a<b}\lambda_{ab}\bigg(\sum_{c\neq a}\lambda_{ac}\bigg)\bigg(\sum_{c\neq b}\lambda_{bc}\bigg), & I_6 &= 2\sum_a\bigg(\sum_{b\neq a}\lambda_{ab}\bigg)\bigg(\sum_{b\neq a}\lambda_{ab}^2\bigg), \label{eq:cubicrowsC}
	\end{align}
\end{subequations}
where $I_1$, $I_2$ and $I_4$ are products of the quadratic invariants \labelcref{eq:invariants}. Expanding the products and sorting the monomials by graph gives the rows of \Cref{tab:cubicgraphs}. In the cube of the sum of the edges, for instance, each edge appears cubed once, each ordered pair of different edges three times and each set of three different edges six times, so that $I_1=8(S_{\rm t}+3S_{\rm dt}+3S_{\rm do}+6S_\triangle+6S_\star+6S_{\rm p})$, which is the first row. The last two need a little more thought. The invariant $I_7$ is built as the trace of the cube of the curvature operator of \Cref{sec:eigen}, with a sum over ordered pairs of labels. Each plane enters it with the two orderings of its labels in each of the three factors, and hence $I_7=8S_{\rm t}$. In $I_8$, the first factor is different from zero only for $\nu=\mu$ and $\sigma=\rho$, or for $\nu=\rho$ and $\sigma=\mu$. In the second option, the second factor forces $\xi=\mu$ and $\tau=\rho$, and the third one vanishes by antisymmetry, while in the first the second one requires $\tau=\xi$. The three factors thus act on the planes $\mu\rho$, $\rho\xi$ and $\xi\mu$, which close a triangle, so that $I_8=6S_\triangle$, with one term for each ordering of the three vertices.

With the table at hand, the coefficient of each graph in the density \labelcref{eq:L3} is the corresponding column of \Cref{tab:cubicgraphs} weighted with the couplings,
\begin{subequations}
	\label{eq:stexample}
	\begin{align}
		s_{\rm t} &= 8c_1+4c_2+2c_3+8c_4+2c_5+4c_6+8c_7 , & s_{\rm do} &= 24c_1+4c_2+8c_4 , \label{eq:sA}\\
		s_{\rm dt} &= 24c_1+8c_2+3c_3+8c_4+2c_5+2c_6 , & s_\star &= 48c_1+12c_2+6c_3 , \label{eq:sB}\\
		s_\triangle &= 48c_1+12c_2+6c_5+6c_8 , & s_{\rm p} &= 48c_1+8c_2+2c_5 , \label{eq:sC}
	\end{align}
\end{subequations}
and the density reads
\begin{equation}
	\cL_3\big|_{\rm BI} = s_{\rm t}S_{\rm t}+s_{\rm dt}S_{\rm dt}+s_{\rm do}S_{\rm do}+s_\triangle S_\triangle+s_\star S_\star+s_{\rm p}S_{\rm p} .
	\label{eq:L3graphs}
\end{equation}
Its second derivatives with respect to the time edges follow from the shape of each graph, in the same way as \labelcref{eq:quadraticHessian}. On the diagonal, they come from the graphs that repeat a time edge, and off the diagonal, from those that contain two time edges, i.e., a corner at the vertex $0$. For $i\neq j$,
\begin{subequations}
	\label{eq:cubicHess}
	\begin{align}
		\frac{\partial^2\cL_3}{\partial\lambda_{0i}^2} &= 6s_{\rm t}\lambda_{0i}+2s_{\rm dt}\left(\lambda_{0j}+\lambda_{0k}+\lambda_{ij}+\lambda_{ik}\right)+2s_{\rm do}\lambda_{jk}, \label{eq:cubicHessA}\\
		\frac{\partial^2\cL_3}{\partial\lambda_{0i}\,\partial\lambda_{0j}} &= 2s_{\rm dt}\left(\lambda_{0i}+\lambda_{0j}\right)+s_\triangle\lambda_{ij}+s_\star\lambda_{0k}+s_{\rm p}\left(\lambda_{ik}+\lambda_{jk}\right). \label{eq:cubicHessB}
	\end{align}
\end{subequations}
For instance, the triple edge $\lambda_{0i}^3$ gives $6s_{\rm t}\lambda_{0i}$ on the diagonal, while the path $\lambda_{ik}\lambda_{0i}\lambda_{0j}$, which runs from the vertex $k$ to the vertex $j$ through $i$ and $0$, gives $s_{\rm p}\lambda_{ik}$ off the diagonal. The edges are independent variables on generic Bianchi I backgrounds, as shown in the proof of \Cref{prop:lovelock}, and the monomials in \labelcref{eq:cubicHess} are all different. The Hessian therefore vanishes if and only if the six coefficients \labelcref{eq:stexample} vanish. Since the table has rank six, these are six independent linear conditions on the eight couplings, whose solution is
\begin{subequations}
	\label{eq:cubicconditions}
	\begin{align}
		c_1 &= -\frac{c_6}{4}+\frac{5c_8}{8}, & c_2 &= 2c_6-\frac{9c_8}{2}, & c_3 &= -2c_6+4c_8, \label{eq:cubicconditionsA}\\
		c_4 &= -\frac{c_6}{4}+\frac{3c_8}{8}, & c_5 &= -2c_6+3c_8, & c_7 &= -\frac{c_8}{2}, \label{eq:cubicconditionsB}
	\end{align}
\end{subequations}
with $c_6$ and $c_8$ free. Inserted into \labelcref{eq:L3}, it gives the trivial family \labelcref{eq:cubicTrivial}. The same computation with two equal scale factors, i.e., with
\begin{equation}
	\lambda_{01} = \lambda_{02}, \qquad \lambda_{12} = H_1^2, \qquad \lambda_{13} = \lambda_{23} = H_1H_3 ,
	\label{eq:twoequaledges}
\end{equation}
and restricted to the accelerations that preserve the equality, leads again to the trivial family. We insert \labelcref{eq:twoequaledges} into \labelcref{eq:L3graphs} and treat the common value of $\lambda_{01}$ and $\lambda_{02}$ as a single variable, still called $\lambda_{01}$. The second derivatives with respect to it and to $\lambda_{03}$ are
\begin{subequations}
	\label{eq:twoequalHess}
	\begin{align}
		\frac{\partial^2\cL_3}{\partial\lambda_{01}^2} &= 12\left(s_{\rm t}+s_{\rm dt}\right)\lambda_{01}+\left(4s_{\rm dt}+2s_\star\right)\lambda_{03} \nonumber\\
		&\quad+\left(4s_{\rm dt}+2s_\triangle\right)H_1^2+4\left(s_{\rm dt}+s_{\rm do}+s_{\rm p}\right)H_1H_3, \label{eq:twoequalHessA}\\
		\frac{\partial^2\cL_3}{\partial\lambda_{01}\,\partial\lambda_{03}} &= \left(4s_{\rm dt}+2s_\star\right)\lambda_{01}+4s_{\rm dt}\lambda_{03}+2s_{\rm p}H_1^2+2\left(s_\triangle+s_{\rm p}\right)H_1H_3, \label{eq:twoequalHessB}\\
		\frac{\partial^2\cL_3}{\partial\lambda_{03}^2} &= 4s_{\rm dt}\lambda_{01}+6s_{\rm t}\lambda_{03}+2s_{\rm do}H_1^2+4s_{\rm dt}H_1H_3. \label{eq:twoequalHessC}
	\end{align}
\end{subequations}
Since $\lambda_{01}$, $\lambda_{03}$, $H_1$ and $H_3$ take independent values, all the coefficients must vanish. The last line gives $s_{\rm t}=s_{\rm dt}=s_{\rm do}=0$, the second one then $s_\star=s_{\rm p}=s_\triangle=0$, and we are back to the six conditions of generic Bianchi I backgrounds. For the quadratic density \labelcref{eq:quadraticL}, it gives the Gauss-Bonnet density found in \Cref{sec:secondorder}.

At cubic order, both computations thus lead to the trivial family \labelcref{eq:cubicTrivial}, whose two densities vanish identically in four dimensions. To see this, we write them in terms of better-known densities. The first one is proportional to the contraction of the Ricci tensor with the tensor that the Gauss-Bonnet density adds to the field equations \cite{Lovelock:1971yv},
\begin{subequations}
	\label{eq:V1GB}
	\begin{align}
		H_{\mu\nu} &\equiv 2\left(RR_{\mu\nu}-2R_{\mu\alpha}R\indices{^\alpha_\nu}-2R_{\mu\alpha\nu\beta}R^{\alpha\beta}+R\indices{_\mu^{\alpha\beta\gamma}}R_{\nu\alpha\beta\gamma}\right)-\frac{1}{2}\,g_{\mu\nu}\cG , \label{eq:GBtensor}\\
		R^{\mu\nu}H_{\mu\nu} &= 2\left(I_2-2I_3-2I_5+I_6\right)-\frac{1}{2}\left(I_1-4I_2+I_4\right) = 2\cV_1 , \label{eq:RH}
	\end{align}
\end{subequations}
where in the second line we have used \labelcref{eq:basis}, the definition \labelcref{eq:quadGB} of $\cG$ and \labelcref{eq:V1}. As recalled after \labelcref{eq:quadraticB}, the tensor $H_{\mu\nu}$ is zero in four dimensions. The second density enters through the combination
\begin{equation}
	3\cV_1+\cV_2 = -\frac{1}{8}\left(I_1-12I_2+16I_3+3I_4+24I_5-24I_6+4I_7-8I_8\right),
	\label{eq:cubicLovelock}
\end{equation}
whose right-hand side is $-1/8$ times the cubic Lovelock density \cite{Pavluchenko:2009wn}, and this density vanishes in fewer than six dimensions \cite{Lovelock:1971yv}.

We now turn to the values of the graphs on FLRW, which we used in \Cref{sec:tensor}. On FLRW, each graph becomes a monomial in $X$ and $Y$ once its time and space edges are counted. For instance, the star centered at the vertex $0$ gives $X^3$, while the three stars around a spatial vertex give $XY^2$ each. In the same way, the six sums become
\begin{subequations}
	\label{eq:graphsFLRW}
	\begin{align}
		S_{\rm t} &= 3X^3+3Y^3, & S_{\rm do} &= 3X^2Y+3XY^2, \label{eq:graphsFLRWA}\\
		S_{\rm dt} &= 6\left(X^3+X^2Y+XY^2+Y^3\right), & S_\star &= X^3+3XY^2, \label{eq:graphsFLRWB}\\
		S_\triangle &= 3X^2Y+Y^3, & S_{\rm p} &= 6X^2Y+6XY^2, \label{eq:graphsFLRWC}
	\end{align}
\end{subequations}
and collecting the powers of $X$ and $Y$ in \labelcref{eq:L3graphs} gives the coefficients of \labelcref{eq:FLRW},
\begin{subequations}
	\label{eq:fn}
	\begin{align}
		f_3 &= 3s_{\rm t}+6s_{\rm dt}+s_\star = 216c_1+72c_2+30c_3+72c_4+18c_5+24c_6+24c_7, \label{eq:f3}\\
		f_2 &= 6s_{\rm dt}+3s_{\rm do}+3s_\triangle+6s_{\rm p} = 6\left(108c_1+24c_2+3c_3+12c_4+7c_5+2c_6+3c_8\right), \label{eq:f2}\\
		f_1 &= 6s_{\rm dt}+3s_{\rm do}+3s_\star+6s_{\rm p} = 648c_1+144c_2+36c_3+72c_4+24c_5+12c_6, \label{eq:f1}\\
		f_0 &= 3s_{\rm t}+6s_{\rm dt}+s_\triangle = 216c_1+72c_2+24c_3+72c_4+24c_5+24c_6+24c_7+6c_8 . \label{eq:f0}
	\end{align}
\end{subequations}
On FLRW, \labelcref{eq:cubicHess} gives the two entries of \labelcref{eq:twoentries},
\begin{subequations}
	\label{eq:hdhoentries}
	\begin{align}
		\chi_{\rm d} &= 6s_{\rm t}X+4s_{\rm dt}\left(X+Y\right)+2s_{\rm do}Y, \label{eq:hdentry}\\
		\chi_{\rm o} &= \left(4s_{\rm dt}+s_\star\right)X+\left(s_\triangle+2s_{\rm p}\right)Y, \label{eq:hoentry}
	\end{align}
\end{subequations}
whose difference is
\begin{subequations}
	\label{eq:hdhoboth}
	\begin{align}
		\chi_{\rm d}-\chi_{\rm o} &= \left(6s_{\rm t}-s_\star\right)X+\left(4s_{\rm dt}+2s_{\rm do}-s_\triangle-2s_{\rm p}\right)Y \label{eq:hdhoA}\\
		&= 2\big[\left(6c_2+3c_3+24c_4+6c_5+12c_6+24c_7\right)X \nonumber\\
		&\phantom{=2\big[}+\left(6c_2+6c_3+24c_4-c_5+4c_6-3c_8\right)Y\big] . \label{eq:hdho}
	\end{align}
\end{subequations}
Since $\cL|_{\rm FLRW}$ must be affine in $X$ and $\chi_{\rm d}-\chi_{\rm o}$ must vanish on every FLRW background, the cubic densities of the second branch are those for which $f_3$, $f_2$ and the two coefficients of \labelcref{eq:hdho} vanish. These are four independent linear conditions on the couplings, which we solve for the first four,
\begin{subequations}
	\label{eq:tensorsafe}
	\begin{align}
		c_1 &= \frac{13c_5}{27}+\frac{77c_6}{108}+\frac{35c_7}{18}+\frac{11c_8}{72}, \label{eq:tensorsafe1}\\
		c_2 &= -\frac{17c_5}{6}-\frac{11c_6}{3}-10c_7-c_8, \label{eq:tensorsafe2}\\
		c_3 &= \frac{7c_5}{3}+\frac{8c_6}{3}+8c_7+c_8, \label{eq:tensorsafe3}\\
		c_4 &= \frac{c_5}{6}+\frac{c_6}{12}+\frac{c_7}{2}+\frac{c_8}{8} . \label{eq:tensorsafe4}
	\end{align}
\end{subequations}
Inserting \labelcref{eq:tensorsafe} into the coefficients of \labelcref{eq:L3graphs}, one finds
\begin{subequations}
	\label{eq:sAB}
	\begin{align}
		\left(s_{\rm t},\,s_{\rm dt},\,s_{\rm do},\,s_\star\right) &= c_B\left(\tfrac{2}{27},\,-\tfrac{1}{9},\,\tfrac{2}{9},\,\tfrac{4}{9}\right), \label{eq:sABa}\\
		\left(s_\triangle,\,s_{\rm p}\right) &= c_A\left(-8,\,4\right)+c_B\left(\tfrac{4}{9},\,-\tfrac{2}{9}\right), \label{eq:sABb}
	\end{align}
\end{subequations}
with $c_A$ and $c_B$ given by \labelcref{eq:cAcB}. The numbers that multiply $c_B$ are the graph content of $\cB=y_1y_2y_3$, as one finds by expanding \labelcref{eq:Byi}, while the remaining terms, $-8c_AS_\triangle+4c_AS_{\rm p}$, are $c_A\cA$ by \labelcref{eq:ABa}. This proves \labelcref{eq:twocouplings}.

Finally, we derive the properties of the Weyl tensor used in \Cref{sec:cubicfamily,sec:nonpoly}. On Bianchi I, it is diagonal in the same frame as the Riemann tensor. To see this, we use the decomposition of the Riemann tensor into the Weyl tensor and terms built from the Ricci tensor, which in four dimensions reads \cite{Stephani:2003tm}
\begin{equation}
	C\indices{^{ab}_{cd}} = R\indices{^{ab}_{cd}}-2\,\delta\indices{^{[a}_{[c}}R\indices{^{b]}_{d]}}+\frac{R}{3}\,\delta\indices{^{[a}_{[c}}\delta\indices{^{b]}_{d]}} ,
	\label{eq:weyldecomp}
\end{equation}
where the square brackets denote antisymmetrization with unit weight. As we saw before \labelcref{eq:invariants}, the Ricci tensor is diagonal in the orthonormal frame, so that each term on the right-hand side vanishes unless the pair $cd$ is $ab$ or $ba$. For $c=a$ and $d=b$, the second term gives minus half the sum of the Ricci entries of the directions $a$ and $b$, i.e., of the edges that meet at these two vertices. The third one gives $R/6$, and the eigenvalues of the Weyl tensor are
\begin{equation}
	C\indices{^{ab}_{ab}} = \lambda_{ab}-\frac{1}{2}\bigg(\sum_{c\neq a}\lambda_{ac}+\sum_{c\neq b}\lambda_{bc}\bigg)+\frac{R}{6} \qquad \text{(no sum)} .
	\label{eq:weyleigen}
\end{equation}
For the plane $0i$, the two sums in \labelcref{eq:weyleigen} contain all the edges except $\lambda_{jk}$, and $\lambda_{0i}$ twice, so that they add up to $R/2+\lambda_{0i}-\lambda_{jk}$ by \labelcref{eq:invR}. The same holds for the complementary plane $jk$ with $\lambda_{0i}$ and $\lambda_{jk}$ exchanged, and both eigenvalues are equal to $y_i/2$, with $y_i$ given by \labelcref{eq:Byi}. In $C_3$, as in $I_7$, each plane enters with the two orderings of its labels in each of the three factors, and hence with a factor $8$. The six planes therefore give $16\sum_i(y_i/2)^3$, i.e.,
\begin{equation}
	C_3 = 2\sum_iy_i^3 .
	\label{eq:W3yi}
\end{equation}
Since $\sum_iy_i=0$ implies $\sum_iy_i^3=3\,y_1y_2y_3$, the density \labelcref{eq:ABb} thus reduces to \labelcref{eq:Byi}. In $C_2$, each plane enters four times, as in \labelcref{eq:invRiem}, and the two planes $0i$ and $jk$ together give $2y_i^2$. In $C_{ZZ}$, only the components with $\rho\sigma=\mu\nu$ contribute, and each plane enters with the two orderings of its labels, which leads to \labelcref{eq:npinvariants}.

\section{Derivation of the rates}
\label{app:rates}

In this appendix, we derive the rates \labelcref{eq:ratesA,eq:ratesB} from the minisuperspace Lagrangian $L_{\rm BI}$ of the action \labelcref{eq:action}. We collect the three Misner variables \labelcref{eq:misner} in the vector $q=(\alpha,\psi_+,\psi_-)$. Since $L_{\rm BI}$ depends on $q$, $\dot q$ and $\ddot q$, its Euler-Lagrange equations are \labelcref{eq:EL} with $L=L_{\rm BI}$, and we call $E$ their left-hand side, which is now a vector with one entry for each variable. For $\psi_\pm$, $E=0$ is the conservation law \labelcref{eq:equationsA}. The action is invariant under $t\to t+\xi(t)$, which changes $q$ by $\xi\dot q$ and the lapse by $d(\xi\cN)/dt$, and an integration by parts then shows that the time derivative of the constraint is a combination of the entries of $E$ with the velocities $\dot q$ as coefficients. Since the coefficient of the entry for $\alpha$ is $H$, this entry is implied by the constraint \labelcref{eq:equationsB} and by the equations of $\psi_\pm$ whenever $H\neq0$. Conversely, a solution of $E=0$ preserves the value of the constraint, so that a perturbation proportional to $e^{\gamma t}$ with $\gamma\neq0$ leaves it unchanged.

We now perturb the background \labelcref{eq:background} as $q\to q+v\,e^{\gamma t}$, with $v$ a constant vector, and keep the terms that dominate for $|\gamma|\gg H_0$. The second derivatives of $L_{\rm BI}$ with respect to the $m$-th and the $n$-th time derivatives of $q$, evaluated on the background, form a matrix $L_{mn}$, in terms of which the linearization of $E$ reads
\begin{subequations}
	\label{eq:linEL}
	\begin{align}
		\delta E &= \sum_{m,n=0}^{2}\left(-\frac{d}{dt}\right)^{m}\left[L_{mn}\,\frac{d^{n}}{dt^{n}}\left(v\,e^{\gamma t}\right)\right] = 0 , \label{eq:linELa}\\
		e^{-\gamma t}\,\delta E &= \gamma^4L_{22}v+\gamma^3\big(L_{21}-L_{12}+2\dot L_{22}\big)v \nonumber\\
		&\quad+\gamma^2\big(L_{20}+L_{02}-L_{11}-\dot L_{12}+2\dot L_{21}+\ddot L_{22}\big)v+O(\gamma) , \label{eq:linELb}
	\end{align}
\end{subequations}
where the second line follows from carrying out the time derivatives, and $O(\gamma)$ stands for the terms with one power of $\gamma$ or none. The leading term contains $L_{22}$, which is the kinetic matrix $\cK$ of \labelcref{eq:kinetic}, of order $\epsilon$. The coefficient of $\gamma^3$ is also of order $\epsilon$, since $\dot L_{22}$ is of the same order as $L_{22}$ and $L_{21}-L_{12}$ vanishes on de Sitter, where $L_{21}$ is diagonal by the symmetry under the permutations of the three axes and $L_{12}$ is its transpose. At order $\gamma^2$, however, there are terms that survive on de Sitter, among them the time derivatives of $L_{12}$ and $L_{21}$, because on de Sitter these matrices depend on time through the overall factor $e^{3\alpha}$ of the Lagrangian. Leaving out $\ddot L_{22}$, which is again of order $\epsilon$, we find at $t=0$
\begin{equation}
	\cW \equiv L_{11}+\dot L_{12}-2\dot L_{21}-L_{20}-L_{02} = -\frac{6\,\cT}{\Mp^2}\,{\rm diag}\left(1,-1,-1\right)+O(\epsilon) ,
	\label{eq:massmatrix}
\end{equation}
with $\cT$ as defined in \labelcref{eq:friedmannB}. For $\beta=0$, \labelcref{eq:massmatrix} is the matrix that follows from the Lagrangian of GR, i.e., from \labelcref{eq:LGR} with the factor $\Mp^2/2$ of \labelcref{eq:action}. The cubic terms thus only replace $\Mp^4$ by $\cT$, which is the statement that the mass terms are $\cT/\Mp^4$ times those of GR.

With these expressions, \labelcref{eq:linEL} becomes
\begin{equation}
	\gamma^2\left(\gamma^2\cK-\cW\right)v = 0
	\label{eq:leading}
\end{equation}
up to subleading terms. Since $\cK$ is of order $\epsilon$ and $\cW$ of order $\epsilon^0$, both terms are of the same order for $\gamma^2\sim1/\epsilon$. The terms that we have dropped are suppressed with respect to them by powers of $H_0/\gamma$, which is of order $\sqrt{\epsilon}$ for fixed couplings away from $\cT=0$, as discussed in \Cref{sec:interpretation}, and it is in this sense that the coefficients can be frozen. The rates are \mbox{therefore the solutions of}
\begin{equation}
	\det\left(\gamma^2\cK-\cW\right) = 0 .
	\label{eq:det}
\end{equation}
We insert \labelcref{eq:kinetic,eq:massmatrix} and write $\gamma^2$ in terms of $\nu$ as in \labelcref{eq:ratesA}, with $r=\kappa/c_A$, to find
\begin{subequations}
	\label{eq:detcubic}
	\begin{align}
		\gamma^2\cK-\cW &= \frac{6\,\cT}{\Mp^2\,\nu}\begin{pmatrix} \nu & -3\cos\vartheta & -3\sin\vartheta \\ -3\cos\vartheta & -\nu-r\cos\vartheta & r\sin\vartheta \\ -3\sin\vartheta & r\sin\vartheta & -\nu+r\cos\vartheta \end{pmatrix}, \label{eq:detcubicA}\\
		\det\left(\gamma^2\cK-\cW\right) &= \frac{216\,\cT^3}{\Mp^6\,\nu^3}\left[\nu^3-\left(r^2-9\right)\nu-9\,r\cos(3\vartheta)\right], \label{eq:detcubicB}
	\end{align}
\end{subequations}
which, for $c_A\nu\neq0$, vanishes precisely on the roots of the cubic \labelcref{eq:ratesB}, since $\cT\neq0$.

The rates \labelcref{eq:offdiag} of the off-diagonal components follow from the same expansion. For a homogeneous metric with flat spatial sections, the curvature in an orthonormal frame is fixed by the extrinsic curvature $K_{ij}$ of the sections and by the components $R_{0i0j}$, since the Gauss and Codazzi equations give
\begin{equation}
	R_{ijkl} = K_{ik}K_{jl}-K_{il}K_{jk}, \qquad R_{0ijk} = 0 .
	\label{eq:gausscodazzi}
\end{equation}
We switch on one off-diagonal component $u(t)$ of the spatial metric through the coframe $\theta^i=a_i\,(dx^i+u\,\delta^i_p\,dx^q)$, for one pair of directions $p\neq q$, and insert the resulting $K_{ij}$ and $R_{0i0j}$ into the action \labelcref{eq:action}. The Lagrangian depends on $\dot u$ and $\ddot u$ but not on $u$, since a constant $u$ is removed by the change of coordinates $x^p\to x^p-u\,x^q$. The expansion \labelcref{eq:linELb} then holds for $u$ with $L_{20}=L_{02}=0$, and $L_{11}$ and $L_{12}$ are of order $\epsilon^0$. As for the anisotropies, $L_{22}$ is instead of order $\epsilon$. The reason is that $\ddot u$ enters the curvature through $R_{0p0q}$. On FLRW, a rotation of the frame by 45 degrees in the plane of $p$ and $q$ turns this component into half the difference of $R_{0p0p}$ and $R_{0q0q}$. The second derivative of the density with respect to it is thus proportional to $\chi_{\rm d}-\chi_{\rm o}$, which vanishes in the second branch. Since $L_{21}=L_{12}$, the rate of $u$ at leading order is
\begin{equation}
	\gamma^2 = \frac{L_{11}-\dot L_{12}}{L_{22}} ,
	\label{eq:offdiagrate}
\end{equation}
and on the background \labelcref{eq:background} this is \labelcref{eq:ratesA} with \labelcref{eq:offdiag}. More explicitly, for the pair of directions $p$ and $q$, with $k$ the third direction, we find at $t=0$
\begin{equation}
	L_{11}-\dot L_{12} = \frac{\cT}{2\Mp^2}+O(\epsilon), \qquad L_{22} = -\frac{\beta\,\kappa\,H_0\,\dot\psi_k}{\Mp^2}+O(\epsilon^2)
	\label{eq:offdiagL}
\end{equation}
for any direction of the shear, so that \labelcref{eq:offdiagrate} gives \labelcref{eq:offdiaggamma} whenever $\kappa\dot\psi_k\neq0$. The way in which $L_{22}$ depends on the direction is fixed by the rotations. At first order, it is linear in the shear and quadratic in the accelerations of the spatial metric, which form a traceless symmetric matrix $U$, and the only invariant of this kind is ${\rm tr}(\Sigma\,U^2)$, with $\Sigma={\rm diag}(\dot\psi_1,\dot\psi_2,\dot\psi_3)$. For a diagonal $U$, it gives the anisotropic block of \labelcref{eq:kinetic}, and for the off-diagonal one it is proportional to $\dot\psi_k$.

The expressions of this work have been derived with the tensor algebra package xAct for Mathematica and with scripts in Python. The main results, including the rates \labelcref{eq:ratesA,eq:ratesB}, have been obtained independently with both.

\bibliographystyle{JHEP}
\bibliography{references}

\end{document}

%% file: figures/misner-cell.tex
\begin{figure}[t]
\centering
\definecolor{MisnerInk}{HTML}{142B40}
\definecolor{MisnerBlue}{HTML}{155C99}
\definecolor{MisnerMinus}{HTML}{B24617}
\definecolor{MisnerGhost}{HTML}{667580}
\resizebox{.98\linewidth}{!}{%
\begin{tikzpicture}[font=\small,text=MisnerInk,inner sep=1pt,line cap=round,line join=round,
  boundary/.style={line width=.78pt,draw=MisnerInk},
  before/.style={draw=MisnerGhost,line width=.57pt,dash pattern=on 2.3pt off 1.65pt},
  change/.style={-{Stealth[length=4.0pt,width=4.2pt]},line width=1.08pt,
   preaction={draw=white,line width=2.3pt}},
  positive/.style={change,draw=MisnerBlue},negative/.style={change,draw=MisnerMinus}]
\newcommand{\AGmisnercell}[6]{%
 \node[font=\normalsize] at (#1,2.06) {#5};
 \node[font=\normalsize] at (#1,-1.95) {$#6$};
 \begin{scope}[shift={(#1,0)}, x={(0cm,.93cm)}, y={(-.81cm,-.295cm)}, z={(.81cm,-.295cm)}]
  \pgfmathsetmacro{\hx}{.81*(1+.175*(#2))}
  \pgfmathsetmacro{\hy}{.81*(1+.175*(#3))}
  \pgfmathsetmacro{\hz}{.81*(1+.175*(#4))}
  \def\refside{.81}
  \foreach \d/\a/\b/\c in {B/\refside/\refside/\refside,N/\hx/\hy/\hz}{
    \coordinate (\d top) at (\a,-\b,-\c);
    \coordinate (\d l)  at (\a,\b,-\c);
    \coordinate (\d r)  at (\a,-\b,\c);
    \coordinate (\d m)  at (\a,\b,\c);
    \coordinate (\d ll) at (-\a,\b,-\c);
    \coordinate (\d rr) at (-\a,-\b,\c);
    \coordinate (\d low) at (-\a,\b,\c);
  }
  \fill[fill=MisnerBlue!5] (Ntop)--(Nl)--(Nm)--(Nr)--cycle;
  \fill[fill=MisnerBlue!13] (Nl)--(Nm)--(Nlow)--(Nll)--cycle;
  \fill[fill=MisnerBlue!25] (Nr)--(Nm)--(Nlow)--(Nrr)--cycle;
  \draw[before] (Btop)--(Bl)--(Bll)--(Blow)--(Brr)--(Br)--cycle
       (Bl)--(Bm)--(Br) (Bm)--(Blow);
  \draw[boundary] (Ntop)--(Nl)--(Nll)--(Nlow)--(Nrr)--(Nr)--cycle
       (Nl)--(Nm)--(Nr) (Nm)--(Nlow);
  \ifnum#2=1
    \draw[positive] ({\hx+.25},0,0)--({\hx+.88},0,0);
  \fi
  \ifnum#2=-2
    \draw[negative] ({\hx+1.29},0,0)--({\hx+.28},0,0);
  \fi
  \draw[positive] (.12,{\hy+\hz-.35},0)--(.12,{\hy+\hz+.40},0);
  \pgfmathparse{#4>0?1:0}
  \ifnum\pgfmathresult=1
    \draw[positive] (.12,0,{\hz+\hy-.35})--(.12,0,{\hz+\hy+.40});
  \else
    \draw[negative] (.12,0,{\hz+\hy+.40})--(.12,0,{\hz+\hy-.35});
  \fi
 \end{scope}}
\AGmisnercell{0}{1}{1}{1}{Volume \(\ddot\alpha\)}{(+1,+1,+1)}
\AGmisnercell{4.83}{-2}{1}{1}{Anisotropy \(\ddot\psi_{+}\)}{(-2,+1,+1)}
\AGmisnercell{9.66}{0}{sqrt(3)}{-sqrt(3)}{Anisotropy \(\ddot\psi_{-}\)}{(0,+\sqrt3,-\sqrt3)}
\begin{scope}[shift={(-3.25,-1.22)},font=\small]
 \foreach \a/\l in {90/1,200/2,340/3}{
     \draw[MisnerInk,line width=.7pt,-{Stealth[length=3.5pt,width=3.7pt]}] (0,0)--(\a:.55);
     \node at (\a:.78) {$\l$};}
 \fill[MisnerInk] (0,0) circle[radius=1.2pt];
\end{scope}
\node at (-3.25,-1.95) {$\delta\lambda_{0i}/q$};
\end{tikzpicture}%
}
\caption{Effect of the three Misner accelerations on a comoving cell, starting from FLRW. Each variation increases one of $\ddot\alpha$, $\ddot\psi_+$ and $\ddot\psi_-$ by $q>0$ at fixed scale factors and Hubble rates, which by \labelcref{eq:lambdaMisner} changes the time edges by the amounts $\delta\lambda_{0i}$ given below each cell in units of $q$. The dashed cube is the unperturbed cell a short time $\Delta t$ later, and the solid one is the perturbed cell, whose side along the axis $i$ changes by the fraction $\delta\lambda_{0i}\,\Delta t^2/2$, exaggerated here. Only the first variation changes the volume at this order.}
\label{fig:misner-cell}
\end{figure}

%% file: figures/cyclic-mean.tex
\begin{figure}[t]
\centering
\definecolor{CyclicInk}{HTML}{152C41}
\definecolor{CyclicTime}{HTML}{155C99}
\definecolor{CyclicSpaceedge}{HTML}{813E1E}
\resizebox{.99\linewidth}{!}{%
\begin{tikzpicture}[font=\small,text=CyclicInk,inner sep=1pt,line cap=round,line join=round,
  spatial/.style={draw=CyclicSpaceedge,dash pattern=on 2pt off 1.8pt,line width=.65pt},
  temporal/.style={draw=CyclicTime,line width=1pt},
  vl/.style={circle,draw=CyclicInk,inner sep=0pt,minimum size=9.2pt,fill=white,font=\scriptsize,line width=.5pt},
  tl/.style={pos=.56,text=CyclicTime,fill=white,inner sep=.85pt},
  sl/.style={text=CyclicSpaceedge,outer sep=0pt,inner sep=1.9pt}]
\newcommand{\AGcyclicgraph}[7]{%
 \begin{scope}[shift={(#1,0)}]
  \coordinate (O) at (0,0);
  \foreach \i/\a in {1/90,2/210,3/330}{\coordinate (v\i) at (\a:1.46);}
  \draw[spatial] (v2) -- node[sl,below] {$#5$} (v3);
  \draw[spatial] (v3) -- node[sl,right] {$#6$} (v1);
  \draw[spatial] (v1) -- node[sl,left] {$#7$} (v2);
  \draw[temporal] (O) -- node[tl] {$#2$} (v1);
  \draw[temporal] (O) -- node[tl] {$#3$} (v2);
  \draw[temporal] (O) -- node[tl] {$#4$} (v3);
  \node[vl] at (O) {$0$};
  \foreach \i in {1,2,3}{\node[vl] at (v\i) {$\i$};}
 \end{scope}}
\AGcyclicgraph{0}{t_1}{t_2}{t_3}{s_1}{s_2}{s_3}
\AGcyclicgraph{3.68}{t_3}{t_1}{t_2}{s_3}{s_1}{s_2}
\AGcyclicgraph{7.36}{t_2}{t_3}{t_1}{s_2}{s_3}{s_1}
\AGcyclicgraph{11.48}{\bar t}{\bar t}{\bar t}{\bar s}{\bar s}{\bar s}
\foreach \x in {1.84,5.52}{\node[font=\large] at (\x,.27) {$+$};}
\draw[CyclicInk,line width=.66pt] (-1.55,1.50) -- (-1.70,1.50) -- (-1.70,-1.00) --(-1.55,-1.00);
\draw[CyclicInk,line width=.66pt] (8.91,1.50) -- (9.06,1.50) -- (9.06,-1.00) --(8.91,-1.00);
\node at (-2.01,.27) {$\displaystyle\frac13$};
\node[font=\large] at (9.58,.27) {$=$};
\end{tikzpicture}%
}
\caption{Average over the cyclic relabelings of the spatial axes, which shows the idea behind \Cref{lem:trace}. The time edges (solid) carry the deviations $t_i=\delta\lambda_{0i}$ and the space edges (dashed) the deviations $s_i=\delta\lambda_{jk}$, with $i$, $j$ and $k$ different. The three graphs on the left differ by a cyclic relabeling, and their average is a deviation along FLRW, with $\delta X=\bar t$ and $\delta Y=\bar s$ the means of the $t_i$ and of the $s_i$.}
\label{fig:cyclic-mean}
\end{figure}